\documentclass[aps,prd,reprint,floatfix,nofootinbib,superscriptaddress]{revtex4-2}
\usepackage[T1]{fontenc}
\usepackage{lmodern}
\usepackage{amsmath,amssymb,bm,graphicx,booktabs}
\usepackage{slashed}
\usepackage{placeins}
\usepackage[colorlinks=true,citecolor=blue,linkcolor=blue,urlcolor=blue]{hyperref}
\graphicspath{{figures/}}
\newcommand{\dd}{\mathrm{d}}
\makeatletter
\@booleantrue\raggedcolumn@sw
\newenvironment{widefigurehere}{%
  \par\onecolumngrid\smallskip\noindent
  \begin{minipage}{\textwidth}\centering
  \def\@captype{figure}%
}{%
  \end{minipage}\par\smallskip\twocolumngrid
}
\makeatother

\begin{document}
\title{Baryon-number fluctuations across the chiral transition in a magnetized two-flavor nonlocal PNJL model}
\author{Yiwei Qiu}
\email{qiuyw@mails.ccnu.edu.cn}
\affiliation{Institute of Particle Physics and Key Laboratory of Quark and Lepton Physics (MOE), Central China Normal University, Wuhan 430079, China}
\author{Zhibo Liu}
\email{liu_zhibo@hken.phys.nagoya-u.ac.jp}
\affiliation{Department of Physics, Nagoya University, Nagoya 464-8602, Japan}
\author{Duan She}
\email{sheduan@hnas.ac.cn}
\affiliation{Institute of Particle Physics and Key Laboratory of Quark and Lepton Physics (MOE), Central China Normal University, Wuhan 430079, China}
\affiliation{Institute of Physics, Henan Academy of Sciences, Zhengzhou 450046, China}
\author{Defu Hou}
\email{houdf@mail.ccnu.edu.cn}
\affiliation{Institute of Particle Physics and Key Laboratory of Quark and Lepton Physics (MOE), Central China Normal University, Wuhan 430079, China}
\date{\today}
\begin{abstract}
We calculate second- and fourth-order baryon-number fluctuations across the chiral transition in a magnetized two-flavor nonlocal Polyakov--Nambu--Jona-Lasinio model.
At zero chemical potential the mixed fourth-order number susceptibility weakens relative to the scalar cross-flavor response on heating through the crossover.
Near the transition, the fourth-order baryon susceptibility changes sign more often at higher chemical potential, and the magnetic field and Polyakov potential shift the first crossing.
At the zero-field variance peaks near the model critical endpoints, the mixed term $6\chi_{22}^{ud}/81$ accounts for nearly $3/8$ of the fourth-order baryon response, as expected for one soft mode with equal flavor couplings.
In all seven calibrations this share falls as the field increases, and the odd mixed derivatives reveal a stronger coupling of the soft mode to the up-quark source.
At matched reduced temperatures, the baryon variance approaches the lattice results on the high-temperature side of the crossover.
The zero-field baryon variance band overlaps estimates inferred from STAR at several intermediate beam energies and, for the fit to proton factorial cumulants, at selected higher energies.
\end{abstract}

\maketitle
\raggedbottom

\section{Introduction}
Tracking where baryon number ends up in a nuclear collision provides a probe of the degrees of freedom that transport it. STAR compared baryon and electric-charge transport in isobar collisions and measured the rapidity dependence of the net-proton yield in photonuclear collisions~\cite{STAR:2026tracking}. The combined observations disfavor the valence-quark transport scenarios tested there. Baryon-number fluctuations respond to changes in the carriers of conserved charges and to correlations among them. Net-proton measurements in Au+Au collisions probe part of this response over the range of baryon densities accessed in the beam energy scan~\cite{STAR:2021baryon,STAR:2025zdq,STAR:2021nonmonotonic,Huang:2026starfluctuations}. At the LHC, ALICE measured net-proton cumulants through third order in Pb+Pb collisions~\cite{ALICE:2022netproton}, where the baryon chemical potential at midrapidity is close to zero~\cite{ALICE:2023chempot}.

Lattice quantum chromodynamics (QCD) establishes a chiral crossover at physical quark masses and zero baryon chemical potential~\cite{Aoki:2006we,Aoki:2009sc,Borsanyi:2010bp,Bhattacharya:2014chiral}. The thermal scale depends on the observable used to locate the crossover~\cite{Bazavov:2011nk,HotQCD:2018pds,Mitra:2026crossover,Karsch:2026phase}. The variance of baryon number and its connected fourth cumulant are related to equilibrium pressure derivatives~\cite{Asakawa:2000wh,Jeon:2000wg}. The fourth cumulant remains sensitive to chiral dynamics through the crossover~\cite{Friman:2011pf,Shao:2018baryon,Fu:2021hyperorder} and can change rapidly near a critical endpoint~\cite{Hatta:2003wn,Stephanov:2008qz,Stephanov:2011kurtosis,Mroczek:2021quartic}. Continuum calculations and finite-density expansions give quantitative baryon susceptibilities within their tested domain~\cite{Bazavov:2020bjn,Bazavov:2017eos,Borsanyi:2024higher,Guenther:2026lattice}. Recent lattice studies probe the endpoint through constrained Polyakov-loop potentials~\cite{Borsanyi:2026endpoint} and analytic continuation of baryon susceptibilities~\cite{Clarke:2026eos108}. Functional QCD calculations connect the behavior of the second and fourth cumulants at finite density to the dynamics of the confining gluonic background~\cite{Lu:2026density}. At fixed temperature the fourth derivative measures the curvature of the variance with respect to chemical potential. Independent flavor derivatives resolve the contributions to this curvature.

Strong magnetic fields introduce another scale and distinguish light quarks through their electric charges. The field develops early in a collision and depends on its geometry~\cite{Skokov:2009qp,Deng:2012pc}. Its subsequent evolution involves the electromagnetic response of the plasma~\cite{Tuchin:2013ie,Stewart:2021field,Qiu:2026tdb}. Landau quantization enhances low-temperature chiral symmetry breaking~\cite{Gusynin:1994re,Gusynin:1995gt,Miransky:2015ava}. Early lattice work found a growing condensate and, in heavier-quark simulations, a rising transition temperature~\cite{DElia:2010abb,DElia:2011koc}. At the physical point continuum studies instead observe inverse magnetic catalysis near the crossover~\cite{Bali:2011qj,Bali:2012zg,Ding:2025screening}, for which the sea-quark response is important~\cite{Bruckmann:2013oba}. A fixed temperature can therefore lie on different sides of the crossover as the field changes~\cite{Endrodi:2024cqn}. We compare states at fixed temperature and at fixed ratios to the field-dependent chiral scale.

The Nambu--Jona-Lasinio interaction gives a dynamical description of the constituent quark mass~\cite{Nambu:1961tp,Klevansky:1992qe,Buballa:2003qv}. The axial anomaly mixes flavors in addition to the correlations generated by chiral symmetry breaking~\cite{Adler:1969gk,Kobayashi:1970ji,tHooft:1976rip}. Neutral scalar and pseudoscalar differences distinguish chiral restoration and effective axial restoration~\cite{Cohen:1996ng,GomezNicola:2017bhm}. Lattice calculations connect the latter to the low Dirac spectrum and to topology~\cite{Aoki:2012yj,Ding:2020xlj,Brandt:2024gso}. In a magnetic field they can resolve flavor combinations of neutral chiral and axial partners~\cite{Ding:2026ewc}. Mass and number sources displace the same equilibrium fields through different vertices. Comparing the scalar cross-flavor correlation with the mixed number response probes how these vertices couple to the scalar and color fields through the crossover.

Effective models describe the competition between magnetic splitting and flavor mixing~\cite{Frank:2003ve,Boomsma:2009yk}. Local interactions constrained by lattice information can account for inverse magnetic catalysis~\cite{Farias:2014eca,Ferreira:2014kpa,Endrodi:2019whh}. Studies of magnetized matter have examined spin polarization~\cite{Qiu:2023kwv}, anisotropic spin transport~\cite{Qiu:2026spinHydro}, meson screening~\cite{Fernandez:2025fgp}, and the stability of the homogeneous chiral condensate~\cite{Deng:2026inhomogeneous}. The Polyakov extension adds a color background that changes the thermal quark occupations and contributes to susceptibilities when it relaxes with a source~\cite{Fukushima:2003fw,Ratti:2005jh,Roessner:2006xn,Sasaki:2006ww,Skokov:2010uh}. A nonlocal interaction also gives a momentum-dependent quark mass~\cite{Bowler:1994ir,Plant:1997jr,GomezDumm:2006vz}. Its gauge-covariant Landau projection makes the quark vertex depend on the field even at fixed couplings~\cite{Pagura:2016pwr,GomezDumm:2017iex}. Nonlocal Polyakov models use the chiral and color fields together to describe the transition and its density dependence~\cite{Hell:2008cc,Contrera:2010kz,Carlomagno:2023clk,Dumm:2021vop,Hell:2010threeflavor,Lugones:2026finitesize}. Neutral meson calculations and lattice data now test the model at physical pion mass~\cite{GomezDumm:2017jij,Ding:2026qzu}. The low-energy topological susceptibility fixes a separate anomaly input~\cite{Bonati:2015vqz,Ali:2020jsy}, and the finite-mass Gell-Mann--Oakes--Renner relation offers a vacuum check~\cite{Bordes:2010wy}.

Physical-mass lattice calculations resolve light-flavor splitting and quadratic conserved-charge correlations in a magnetic field~\cite{Ding:2025charges,Ding:2025EOS,Ding:2024magnetometer}. Pressure coefficients for a common light-quark chemical potential include both diagonal and mixed fourth derivatives~\cite{Astrakhantsev:2024mat}. Zero-field stout staggered and M\"obius domain-wall calculations supply complementary flavor information~\cite{DElia:2017flav,Goswami:2026mdwf,Bellwied:2013hierarchy,Bellwied:2015charges}. Three-loop hard-thermal-loop perturbation theory gives a high-temperature reference for the zero-field mixed derivative, and its one-loop application in a magnetic field gives the quadratic response of deconfined matter~\cite{Haque:2014HTLpt,Karmakar:2020magnetic}. Effective-model studies have investigated mixed derivatives and magnetic effects on baryon cumulants~\cite{Mukherjee:2006flav,Ferreira:2018pux,Mao:2025toi,SLopes:2026eet,Cristoforetti:2010susceptibilities,Fu:2013magnetized,Sarkar:2026cross}. Recent work also relates fourth-order baryon--charge correlations to the magnetic field~\cite{Mao:2026magnetometer}. At finite density, field relaxation contributes to higher derivatives~\cite{Gholami:2025cfq,Tawfik:2026critical}.

How does a magnetic field redistribute the fourth-order baryon response between light flavors near a critical endpoint? In the isospin limit, a common change of the two chemical potentials couples to the critical fluctuation, whereas their difference has no such linear coupling~\cite{Hatta:2003wn}. The soft direction in the equilibrium potential can mix several fields~\cite{Haensch:2024mixing}, and the $\sigma$ propagator enters the two-point function of the baryon density~\cite{Wu:2026moat}. Mixed particle cumulants provide a precedent for using ratios to cancel the common amplitude of a critical fluctuation~\cite{Athanasiou:2010ratios}. We isolate the contribution with two derivatives in each flavor.

We calibrate Gaussian and deformed Gaussian interactions to the same vacuum observables and hold the anomaly coupling fixed within each calibration. At zero density the mixed fourth derivative probes how the two flavor variances respond to the shared fields. At finite density we track sign changes in temperature scans at fixed chemical potential. Scanning chemical potential at fixed temperature above each endpoint then resolves the variance peak. We determine the soft mode's flavor couplings from the equilibrium potential at the endpoint and test them against all five independent fourth derivatives at the peak.

Hadron yields relate beam energy to the physical freeze-out temperature and chemical potentials~\cite{Vovchenko2016Freezeout,Andronic2018Freezeout}. Taylor coefficients and analytic continuation of lattice results provide finite-density reference scales~\cite{HotQCD:2018pds,Pasztor2021Pade,Borsanyi:2020crossover,Ding:2027chiralLeeYang}. At zero field, aligning the crossover scales sets the temperature for comparing the baryon variance with a lattice-informed equation of state. Finite acceptance and global baryon-number conservation affect the relation between equilibrium susceptibilities and measured net-proton cumulants~\cite{VovchenkoKoch:2021particlization,Vovchenko2022HydroProton,Poberezhniuk2026SAM3,Vovchenko:2021sam,Bzdak:2013conservation,BraunMunzinger:2021baseline,Zhao:2026criticalHydro}. We therefore compare our finite-density results with the net-baryon observables that Pihan et al.\ inferred from STAR data~\cite{Pihan:2026baryon}.

\section{Model and observables}\label{sec:model}
\subsection{Nonlocal interaction and magnetic background}
We use a light-quark doublet $q=(u,d)^{\mathsf T}$ with degenerate current masses $m_u=m_d=m$ and electric charges $q_u=2e/3$ and $q_d=-e/3$, where $e$ is the elementary charge. The uniform magnetic field $B$ points along the third spatial direction. The Euclidean action is
\begin{align}
S_E={}&\int_x\bar q(-i\slashed D+m)q+\frac{V}{T}\mathcal U(\Phi,T)\notag\\
&-\frac{G}{2}\int_x\left[(j_S^0)^2+\sum_{a=1}^3(j_P^a)^2\right]\notag\\
&-\frac{(1-2c)G}{2}\int_x\left[\sum_{a=1}^3(j_S^a)^2+(j_P^0)^2\right].
\label{eq:action}
\end{align}
The covariant derivative $D_\nu$ contains the electromagnetic and temporal color backgrounds. The Polyakov potential $\mathcal U$ depends on the traced Polyakov loop $\Phi$ and temperature $T$, and $V$ is the spatial volume. The isoscalar scalar and isovector pseudoscalar channels have four-quark coupling $G$. The axial anomaly reduces the coupling in the other two channels to $(1-2c)G$, with the anomaly fraction $c$ fixed for each calibration.
The nonlocal scalar and pseudoscalar currents are
\begin{equation}
\begin{aligned}
j_\Gamma(x)={}&\int\dd^4z\,\mathcal G(z)\,\bar q(x+z/2)\\
&\mathcal W(x+z/2,x)\Gamma\mathcal W(x,x-z/2)q(x-z/2),
\end{aligned}\label{eq:currents}
\end{equation}
with straight gauge links $\mathcal W$ and scalar and pseudoscalar vertices $\Gamma_S^a=\tau^a$ and $\Gamma_P^a=i\gamma_5\tau^a$. Here $\tau^{1,2,3}$ are flavor Pauli matrices and $\tau^0=1$. The Fourier transform of the nonlocal kernel $\mathcal G$ is
\begin{equation}
g_\alpha(p^2)=e^{-p^2/\Lambda^2}\left(1+\alpha\frac{p^2}{\Lambda^2}\right),
\qquad \alpha=0,\;\frac12.\label{eq:kernels}
\end{equation}
Here $p$ is Euclidean momentum and $\Lambda$ sets the scale of the nonlocal regulator. The Gaussian form takes $\alpha=0$ and the deformed Gaussian takes $\alpha=1/2$. The deformation changes the weight of finite momenta while preserving $g_\alpha(0)=1$ and exponential suppression at large momenta. We calibrate both forms to the same vacuum observables to test sensitivity to the choice of regulator. The gauge-covariant construction follows Refs.~\cite{GomezDumm:2017iex,Ali:2020jsy}.

The homogeneous neutral mean fields $\sigma_0$ and $\sigma_3$ describe the scalar flavor sum and difference. Their pseudoscalar counterparts are $\eta_0$ and $\pi_3$. The bosonic contribution to the grand-potential density $\Omega$ is
\begin{equation}
\Omega_{\rm bos}=\frac{\sigma_0^2+\pi_3^2}{2G}
+\frac{\sigma_3^2+\eta_0^2}{2(1-2c)G}.
\end{equation}
The equilibrium parity-even background has $\pi_3=\eta_0=0$ and scalar flavor amplitudes $\sigma_u=\sigma_0+\sigma_3$, $\sigma_d=\sigma_0-\sigma_3$.
The temporal color field $A_4=T\,\operatorname{diag}(\theta,-\theta,0)$ is parametrized by the color angle $\theta$. The traced loop is then real, $\Phi=(1+2\cos\theta)/3$. We find the stationary branches in $X=(\sigma_0/\Lambda,\sigma_3/\Lambda,\theta)$ with $0\leq\Phi\leq1$ and use this real-loop ansatz for the density derivatives.

For $s=p_z^2+\omega_{n\ell f}^2$, with
$\omega_{n\ell f}=(2n+1)\pi T-\ell\theta T-i\mu_f$ and $\ell=1,-1,0$, define $\hat s=s/\Lambda^2$ and $b_f=|q_fB|/\Lambda^2$.
The gauge-covariant Landau projection of Eq.~\eqref{eq:kernels} is
\begin{align}
g_{kf}^{\pm}(s)&=e^{-\hat s}\left[(1+\alpha\hat s)A_{k_\pm}(b_f)
-\alpha b_f A'_{k_\pm}(b_f)\right],\label{eq:ritus}\\
A_j(b)&=\frac{(1-b)^j}{(1+b)^{j+1}}.
\end{align}
The derivative acts on $b$.
At $B=0$ the momentum-space form in Eq.~\eqref{eq:kernels} is recovered directly.
The two allowed spin indices at $k\geq1$ are $k_\pm=k,k-1$; the lowest Landau level has only $k_\pm=0$.
The signed coefficients $A_j(b_f)$ are retained also for $b_f>1$. The nonlocal Landau sums are truncated according to the magnitude of their decreasing tails.
Writing $M_{kf}^{\pm}=m+\sigma_f g_{kf}^{\pm}$, the higher-level determinant is
\begin{equation}
\mathcal F_{kf}=\left[s+2k|q_fB|+M_{kf}^+M_{kf}^-\right]^2
+s\left(M_{kf}^+-M_{kf}^-\right)^2.\label{eq:determinant}
\end{equation}
The lowest-level determinant is $s+M_{0f}^2$.
The interacting quark potential can therefore be written as
\begin{align}
\Omega_q-\Omega_{q,\rm free}={}&-T\sum_{f,\ell,n}\frac{|q_fB|}{2\pi}
\int\frac{\dd p_z}{2\pi}\left\{\ln\frac{s+M_{0f}^2}{s+m^2}\right.\notag\\
&\left.+\sum_{k=1}^{\infty}\ln\frac{\mathcal F_{kf}}{(s+2k|q_fB|+m^2)^2}\right\}.\label{eq:potential}
\end{align}
We add the regularized free magnetic and thermal contribution to the quark difference in Eq.~\eqref{eq:potential}. Section~\ref{sec:framework} specifies the pressure reference used for the thermodynamic comparisons.
At $B=0$ the usual momentum integral replaces the Landau sum.
The same color and chemical-potential shift appears in the kinetic term and in the nonlocal vertex.
The amplitudes $\sigma_f$ are the auxiliary scalar fields.

The primary Polyakov potential is the polynomial prescription~\cite{Ratti:2005jh},
\begin{equation}
\begin{gathered}
\frac{\mathcal U_{\rm p}}{T^4}=-\frac{b_2(T)}{2}\Phi^2-\frac{b_3}{3}\Phi^3+\frac{b_4}{4}\Phi^4,\\
b_2(T)=\sum_{i=0}^3a_i(T_0/T)^i.
\end{gathered}
\end{equation}
The coefficients are $(a_0,a_1,a_2,a_3)=(6.75,-1.95,2.625,-7.44)$, $b_3=0.75$, and $b_4=7.5$. The Polyakov potential uses the temperature scale $T_0=210$ MeV.
We also use the logarithmic potential~\cite{Roessner:2006xn}, defined on $0\leq\Phi<1$, to test the dependence on the Polyakov potential.
\begin{align}
\frac{\mathcal U_{\rm l}}{T^4}&=-\frac{a(T)}{2}\Phi^2+b(T)\ln(1-6\Phi^2+8\Phi^3-3\Phi^4),\\
a(T)&=a_0+a_1T_0/T+a_2(T_0/T)^2,\quad b(T)=b_3(T_0/T)^3.
\end{align}
Here $(a_0,a_1,a_2)=(3.51,-2.47,15.2)$, $b_3=-1.75$, and $T_0=208$ MeV.
Neither prescription is refitted in the magnetic field.

\subsection{Local sources and collective response}
We introduce local scalar and pseudoscalar sources coupled to
\begin{align}
S_\pm&=\frac{\bar uu\pm\bar dd}{\sqrt2},&
P_\pm&=\frac{\bar u i\gamma_5u\pm\bar d i\gamma_5d}{\sqrt2}.\label{eq:operators}
\end{align}
We label their integrated connected susceptibilities by
$\chi_\sigma=\chi_{S_+}$, $\chi_\delta=\chi_{S_-}$,
$\chi_\eta=\chi_{P_+}$, and $\chi_\pi=\chi_{P_-}$.
A local insertion carries no form factor. An auxiliary-field insertion carries $g_\alpha$.
For a source $j$ coupled to an operator in Eq.~\eqref{eq:operators}, let $H=\Omega_{XX}$ denote the equilibrium curvature in the sector that responds to $j$. The matter pressure $p$ equals $-\Omega_{\rm eq}$ up to a vacuum reference. Differentiation gives
\begin{equation}
\chi_{jj}=-\Omega_{jj}+\Omega_{jX}H^{-1}\Omega_{Xj}.\label{eq:response}
\end{equation}
Scalar sources act in the sector $(\sigma_0/\Lambda,\sigma_3/\Lambda,\theta)$ and pseudoscalar sources in $(\eta_0/\Lambda,\pi_3/\Lambda)$. The curvature is evaluated for homogeneous fields at zero external momentum, while the meson poles follow from the momentum-dependent propagator. When $\Phi=0$ or $\Phi=1$ is an active constraint, the inverse acts on the fields free to vary.
We compare the grand potentials of the stationary solutions that satisfy the stability and thermodynamic conditions on their respective branches.
Equation~\eqref{eq:response} includes the collective response emphasized in studies of Polyakov susceptibilities~\cite{Sasaki:2006ww}.

For the flavor correlators $R^{S,P}_{ud}$ of the unnormalized local $u$ and $d$ operators,
\begin{align}
\chi_\sigma-\chi_\delta&=2R^S_{ud},\\
\chi_\pi-\chi_\eta&=-2R^P_{ud},\\
\chi_{\rm top}&=\frac{m^2}{2}(\chi_\pi-\chi_\eta)=-m^2R^P_{ud}.\label{eq:ward}
\end{align}
The last relation uses the axial Ward identity in the model's symmetry-preserving regularization~\cite{Ali:2020jsy,GomezNicola:2017bhm}.
The partner differences $\chi_\pi-\chi_\sigma$ and $\chi_\pi-\chi_\delta$ probe chiral and axial symmetry patterns, respectively~\cite{Ding:2026ewc}.
All local responses use the subtraction of the free vacuum contribution associated with Eq.~\eqref{eq:potential}.
The off-diagonal flavor responses avoid the additive same-flavor contact contribution.
At $c=0$, the model has $\chi_\pi=\chi_\eta$ and $\chi_{\rm top}=0$.
Relaxation of the common Polyakov field can also generate $R^S_{ud}$ at finite temperature.

\subsection{Flavor sources and baryon susceptibilities}
The background has $\mu_u=\mu_d=\mu_B/3$ at vanishing electric-charge chemical potential $\mu_Q$. Here $\mu_B$ is the baryon chemical potential. For the flavor derivatives we vary the sources $z_f=\mu_f/T$ independently at fixed $T$ and $B$. Write $F=\Omega/T^4$ and let $H_z=F_{XX}$ be the scaled curvature on the fields free to vary. Their relaxation gives the flavor covariance
\begin{equation}
 \frac{\partial^2(p/T^4)}{\partial z_f\,\partial z_g}
 =-F_{z_fz_g}+F_{z_fX}H_z^{-1}F_{Xz_g}.
 \label{eq:flavor-covariance}
\end{equation}
At a fixed $\Phi$ only the two scalar fields respond. At an interior unconstrained solution all three fields respond. We write $\chi_{ij}^{ud}=\partial_{z_u}^{\,i}\partial_{z_d}^{\,j}(p/T^4)$ on the selected pure-phase branch. The baryon susceptibilities $\chi_n^B=\partial^n(p/T^4)/\partial(\mu_B/T)^n$ at fixed $\mu_Q$, $T$, and $B$ are then
\begin{align}
 9\chi_2^B&=\chi_{20}^{ud}+2\chi_{11}^{ud}+\chi_{02}^{ud},\notag\\
 81\chi_4^B&=\chi_{40}^{ud}+4\chi_{31}^{ud}+6\chi_{22}^{ud}
                 +4\chi_{13}^{ud}+\chi_{04}^{ud}.
 \label{eq:flavorbaryon}
\end{align}
We write $R_{42}^B=\chi_4^B/\chi_2^B$ and denote the individual flavor variances by $\chi_2^u=\chi_{20}^{ud}$ and $\chi_2^d=\chi_{02}^{ud}$. The baryon--charge covariance is $9\chi_{11}^{BQ}=2\chi_{20}^{ud}+\chi_{11}^{ud}-\chi_{02}^{ud}$, and the electric-charge variance is $9\chi_2^Q=4\chi_{20}^{ud}-4\chi_{11}^{ud}+\chi_{02}^{ud}$.

For a direction $\boldsymbol a$ in the two flavor sources, the fields respond at first order by $X_1=-H_z^{-1}F_{Xz}\boldsymbol a$. The combined tangent is $\xi=(X_1,\boldsymbol a)$. Its quadratic contribution to the field equations is $w_i=F_{X_i I J}\xi_I\xi_J$, with $I,J$ summed over field and source coordinates. On a differentiable branch the fourth derivative along $\boldsymbol a$ is
\begin{equation}
 D_{\boldsymbol a}^4(p/T^4)=-F^{(4)}[\xi,\xi,\xi,\xi]+3w^{\mathsf T}H_z^{-1}w .
 \label{eq:directional}
\end{equation}
The first term follows the tangent $\xi$, while the second includes the second-order displacement of the fields. Their competition permits a negative fourth cumulant even for positive variance. We differentiate the relaxed covariance and check selected points against independent density and pressure derivatives. Perturbed solutions must stay on the same stable or metastable branch and pass the thermodynamic checks. At coexistence we report each pure phase separately.

With a real Polyakov loop the determinant is even in each flavor chemical potential separately at zero chemical potential. The first field displacement vanishes and $\chi_{11}^{ud}=\chi_{31}^{ud}=\chi_{13}^{ud}=0$ in this prescription. To relate the residual fourth-order terms to the scalar response, set $\widehat\Omega=\Omega/\Lambda^4$, $\widehat H=\widehat\Omega_{XX}$, and $v_f=\widehat\Omega_{u_fu_f,X}$, where $u_f=\mu_f/\Lambda$. The vector $v_f$ gives the field dependence of the fixed-background flavor curvature. At fixed fields the quark determinant factorizes by flavor. Thus
\begin{equation}
 \left.\chi_{22}^{ud}\right|_{\mu_B=0}=v_u^{\mathsf T}\widehat H^{-1}v_d .
 \label{eq:mixedfeedback}
\end{equation}
The diagonal fourth derivative also receives an explicit quark term. We define the Polyakov contribution to $\chi_{22}^{ud}$ by subtracting the fixed-$\Phi$ result on the same equilibrium background, with the scalar fields relaxed in both calculations.

Four source directions isolate the mixed term. For displacements $(\delta z_u,\delta z_d)=(a,b)z$ about a common background, let $C_4(a,b)=\partial_z^4(p/T^4)|_{z=0}$. Then
\begin{equation}
 12\chi_{22}^{ud}=C_4(1,1)+C_4(1,-1)-2C_4(1,0)-2C_4(0,1).
 \label{eq:fourprofiles}
\end{equation}
The sum cancels the odd mixed terms and the subtraction removes the diagonals. If all sources start at zero, the coefficients of $(\mu_B/T)^{2n}$ along the direction with equal light-quark chemical potentials are $c_{2n}^B=\chi_{2n}^B/(2n)!$. In a three-flavor theory the same trajectory, with zero strange-quark chemical potential $\mu_s$, corresponds to strangeness chemical potential $\mu_S=\mu_B/3$.

\subsection{Neutral mesons and vacuum calibration}
Table~\ref{tab:parameters} labels the Gaussian ($\alpha=0$) and deformed Gaussian ($\alpha=1/2$) fits by G and D followed by $C_0=(-\langle\bar uu\rangle_{\rm vac})^{1/3}$ in MeV. The ratio $r=2mC_0^3/(m_\pi^2 f_\pi^2)$ tests the Gell-Mann--Oakes--Renner relation.
For each vacuum calibration we fix $c$ through Eq.~\eqref{eq:ward} at $T=B=0$ by matching $\chi_{\rm top}^{1/4}$ to the central value and the two limits of the isospin-degenerate benchmark $77.8(4)$ MeV~\cite{Bonati:2015vqz}. The two limits probe the sensitivity of the scalar and density responses to the interaction that mixes the light flavors.

At zero temperature and vanishing transverse momentum, the neutral pseudoscalar inverse propagator in the $(\eta_0,\pi_3)$ basis, with $q_\parallel=(q_4,q_z)$, is
\begin{equation}
\begin{split}
\mathcal D_P^{-1}(q_\parallel^2)&=\frac{1}{G}\mathrm{diag}\big((1-2c)^{-1},1\big)\\
&-K_P^{\mathsf T}\mathrm{diag}(\Pi_u^{gg},\Pi_d^{gg})K_P.
\end{split}
\end{equation}
Here $K_P$ has rows $(1,1)$ and $(1,-1)$. The loop $\Pi_f^{gg}$ contains two nonlocal vertices; its Landau representation follows Ref.~\cite{GomezDumm:2017jij}.
We follow the light pole continuously connected to the vacuum pion. Its normalized mixing vector $e_P=(e_\eta,e_3)^{\mathsf T}$ obeys $\mathcal D_P^{-1}(-m_\pi^2)e_P=0$, and its residue is $Z_\pi^{-1}=e_P^{\mathsf T}(\partial\mathcal D_P^{-1}/\partial q_\parallel^2)e_P$ at that pole.
The axial Ward identity gives the longitudinal decay constant,
\begin{equation}
\begin{split}
m_\pi^2 f_\pi=m\sqrt{Z_\pi}\big|&
(\Pi_u^{1g}-\Pi_d^{1g})e_\eta\\
&+(\Pi_u^{1g}+\Pi_d^{1g})e_3\big|_{q_\parallel^2=-m_\pi^2},
\end{split}
\end{equation}
Here $f_\pi$ denotes the longitudinal decay constant, shown as $f_\pi^\parallel$ in Fig.~\ref{fig:vacuum}, and $\Pi_f^{1g}$ has one local and one nonlocal vertex.

The vacuum calibration uses $m_\pi=139.0$ MeV and $f_\pi=92.4$ MeV.
For the subtracted single-flavor condensate we take $C_0=240$ and $260$ MeV. The Gaussian fits refine those of Refs.~\cite{GomezDumm:2006vz,Contrera:2010kz} at the physical pion mass. We fit the deformed Gaussian to the same targets.
Comparing $r$ with the finite-mass sum-rule estimate $0.938\pm0.016$~\cite{Bordes:2010wy} requires the same condensate prescription.

We retain the seven combinations that reproduce the lattice crossover at $B=\mu_B=0$. G240 with the logarithmic potential gives a first-order transition for all three values of $c$. We include it only as a reference for the individual flavor variances.

\section{Thermodynamics and chiral temperature scales}\label{sec:framework}
\subsection{Matter thermodynamics}
We subtract the vacuum pressure at the same field and exclude the Maxwell energy. The longitudinal matter pressure, entropy, baryon and energy densities are
\begin{align}
 p_\parallel&=-\Omega_{\rm eq}(T,\mu_B;B)+\Omega_{\rm vac}(0,0;B),\notag\\
 s&=\left.\frac{\partial p_\parallel}{\partial T}\right|_{\mu_B,B},\qquad
 n_B=\left.\frac{\partial p_\parallel}{\partial\mu_B}\right|_{T,B},\notag\\
 \varepsilon&=-p_\parallel+Ts+\mu_Bn_B .
 \label{eq:eos}
\end{align}
The vacuum subtraction in Eq.~\eqref{eq:eos} leaves the derivatives with respect to $T$ and $\mu_B$ at fixed field unchanged. We check selected states with independent derivatives of the pressure. In particular, the equilibrium derivative $n_B$ must agree with the sum of the two flavor densities divided by three.

The thermodynamic profiles and the corresponding magnetic transition scales are shown in Appendix~\ref{app:thermodynamic-calibration}.

\subsection{Zero-temperature magnetic response}
Figure~\ref{fig:vacuum} compares the condensate, neutral pion mass and longitudinal decay constant at zero temperature with continuum lattice results~\cite{Ding:2026qzu}. We adopt the lattice normalization
\begin{equation}
\Delta\Sigma_{ud}(B)=-\frac{m}{M_{\rm ref}^2F_{\rm ref}^2}
\sum_{f=u,d}\left[\langle\bar q_fq_f\rangle_B-\langle\bar q_fq_f\rangle_0\right].
\end{equation}

The reference values $M_{\rm ref}=135$ MeV and $F_{\rm ref}=86$ MeV set this normalization. The neutral-meson comparison relates a model eigenstate with $\eta_0$--$\pi_3$ mixing to the lattice pion correlator built from connected contractions.

The lighter neutral state accompanies a stronger condensate and a larger axial decay constant in both interactions. The mass and axial residue thus describe distinct aspects of magnetic catalysis. Matching the vacuum inputs brings the two model curves close together. The lattice comparison follows the same magnetic trends, with the model giving a shallower rise of the decay constant over the common field range.

\subsection{Temperature assignments}
\label{sec:thermal-scales}
At each $(eB,\mu_B)$ we locate a crossover from an extremum of the light-quark condensate slope along a continuous branch. For a first-order transition we find the coexistence temperature by equating the grand potentials of two distinct phases that satisfy the thermodynamic conditions. We denote either temperature by $T_{\rm tr}$ and keep each distinct crossover or coexistence temperature. At coexistence the two phases are treated separately. In model comparisons, $\tau=T/T_{\rm tr}$ uses the temperature for that calibration, field, and chemical potential. Comparing at fixed $T$ puts the states at the same physical temperature. At fixed $\mu_B$, matching $\tau$ can change both $T$ and $\mu_B/T$.

For the freeze-out comparison, $T_\chi$ is the condensate inflection temperature on a resolved crossover branch. We retain the physical $\mu_B$ of the yield fit and evaluate the model at
\begin{equation}
 T_{\rm model} =
 T_{\chi,\rm model}(\mu_B,eB)
 \frac{T_{\rm fo}}{T_{\chi,\rm QCD}(\mu_B,0)} .
 \label{eq:reduced_freezeout}
\end{equation}
The HotQCD scale uses $2+1$ flavors with $n_S=0$ and $n_Q=0.4n_B$~\cite{HotQCD:2018pds}. At the two lowest beam energies in the comparison with Pihan et al., the temperature estimate uses the zero-field $[3/4]$ Pad\'e continuation of P\'asztor et al.~\cite{Pasztor2021Pade}.

\onecolumngrid
\clearpage
\noindent\begin{minipage}{\textwidth}
\makeatletter\def\@captype{table}\makeatother
\caption{Vacuum calibrations at the physical pion mass for the Gaussian (G) and deformed Gaussian (D) interactions. $C_0=(-\langle\bar uu\rangle_{\rm vac})^{1/3}$. Pale colored regions in the figures span the sampled results across the three $c$ values. The two Polyakov potentials share the quark vacuum parameters. Here $b_u^{\rm max}=2eB_{\rm max}/(3\Lambda^2)$ at $eB_{\rm max}=2.51\ \mathrm{GeV}^2$.}\label{tab:parameters}
\begin{ruledtabular}
\begin{tabular}{lccccccc}
Kernel & $C_0$ [MeV] & $m$ [MeV] & $\Lambda$ [MeV] & $G\Lambda^2$ & $r$ & $b_u^{\rm max}$ & $c$ \\
G & 240 & 5.75173 & 752.213 & 20.6501 & 0.964025 & 2.95734 & $(0.110777,0.131139,0.159759)$ \\
D & 240 & 5.75526 & 646.220 & 11.8582 & 0.964618 & 4.00702 & $(0.110474,0.130704,0.159098)$ \\
G & 260 & 4.57527 & 903.372 & 17.5332 & 0.974975 & 2.05045 & $(0.097675,0.114756,0.138334)$ \\
D & 260 & 4.57892 & 768.641 & 10.3563 & 0.975752 & 2.83227 & $(0.096214,0.112997,0.136142)$ \\
\end{tabular}
\end{ruledtabular}
\par\medskip
\begingroup
\centering
\makeatletter\def\@captype{figure}\makeatother
\includegraphics[width=\textwidth]{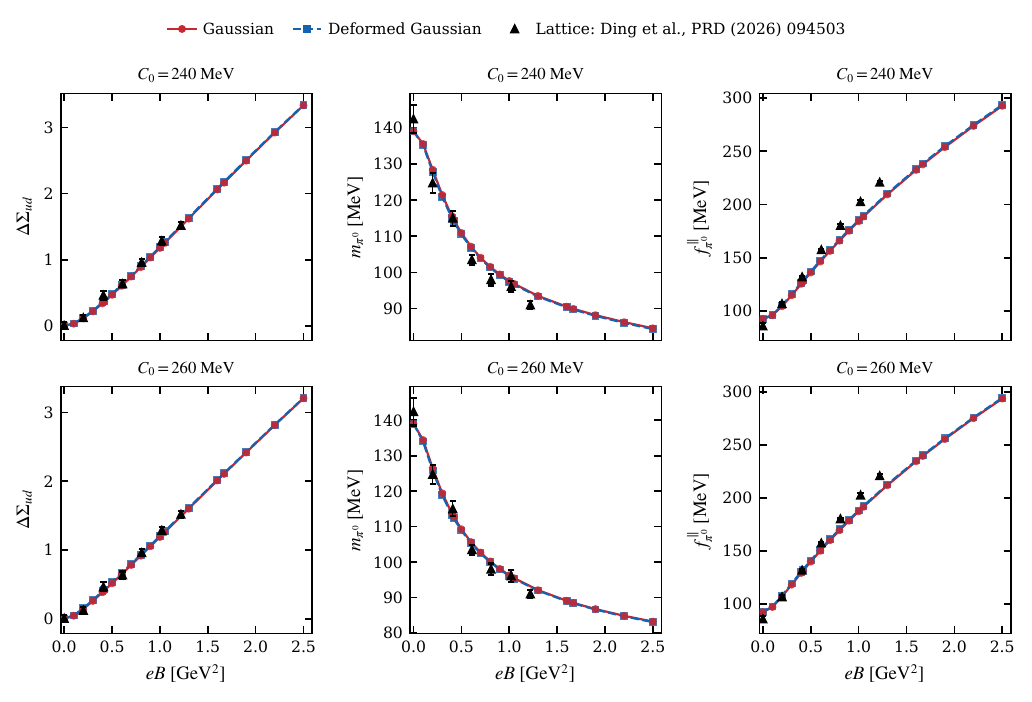}
\caption{Magnetic response of the light condensate, neutral pseudoscalar mass and longitudinal axial decay constant at zero temperature. Lines connect the sampled model fields. Black points show continuum lattice results.}\label{fig:vacuum}
\par\endgroup
\end{minipage}\par\medskip
\twocolumngrid

\section{Flavor and baryon fluctuations at zero chemical potential}\label{sec:responses}
Figure~\ref{fig:orders} compares the quadratic and fourth-order responses on both sides of the transition. At $\mu_B=0$ the potential is even in each flavor chemical potential for a real Polyakov loop. The mean fields therefore remain unchanged to first order in either source. The baryon variance then samples the quark occupations on the equilibrium background, with $9\chi_2^B=\chi_2^u+\chi_2^d$. The sum masks the different magnetic responses of the two flavors.

The mean fields do respond at second order in the sources. This response enters the fourth derivatives of the pressure. The diagonal derivatives also receive a contribution from the quark occupations at fixed fields. Since the quark determinant factorizes by flavor at fixed fields, the mixed derivative isolates the response of the shared scalar and color fields.

\onecolumngrid
\clearpage
\begin{widefigurehere}
\centering
\includegraphics[width=.90\textwidth]{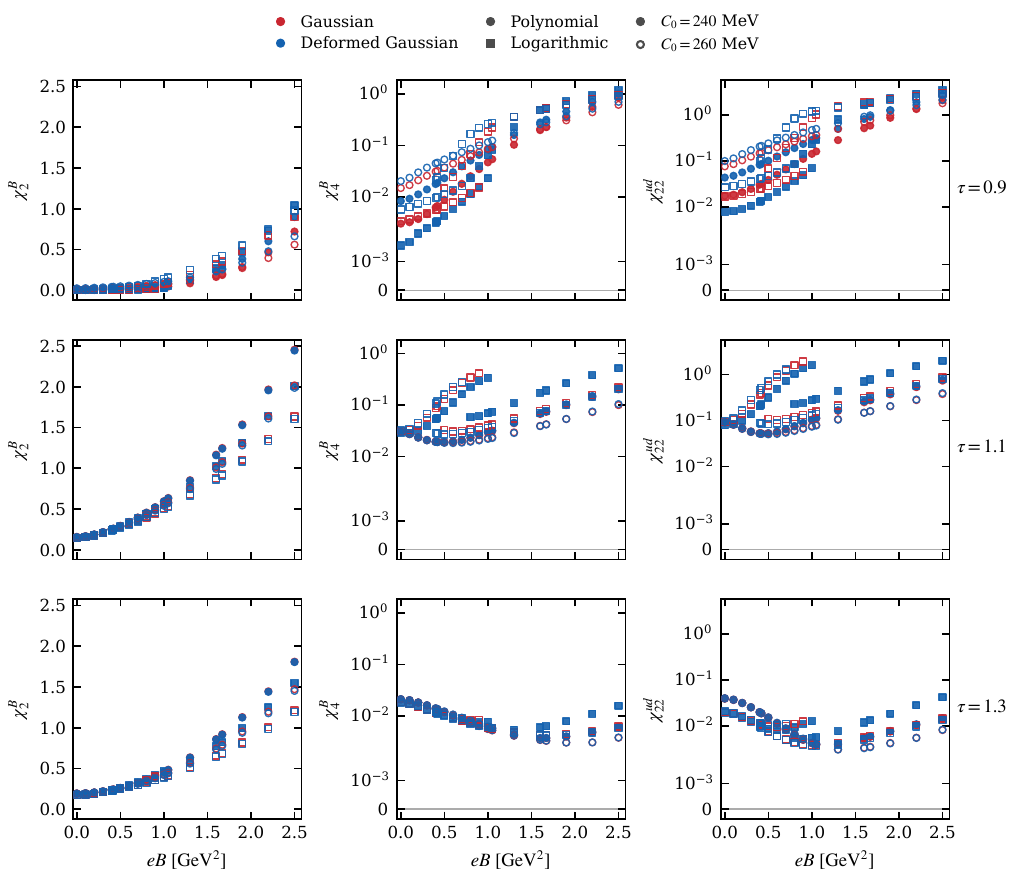}
\caption{Quadratic baryon, quartic baryon and mixed quartic light-flavor responses at the central value of $c$. Rows show $\tau=0.9$, $1.1$ and $1.3$ in order. Each marker denotes a state that passes the checks. Quartic axes are linear near zero and logarithmic at larger magnitudes.}\label{fig:orders}
\end{widefigurehere}

\par\medskip\noindent\begin{minipage}{\columnwidth}
\makeatletter\def\@captype{figure}\makeatother
\centering
\includegraphics[width=\linewidth]{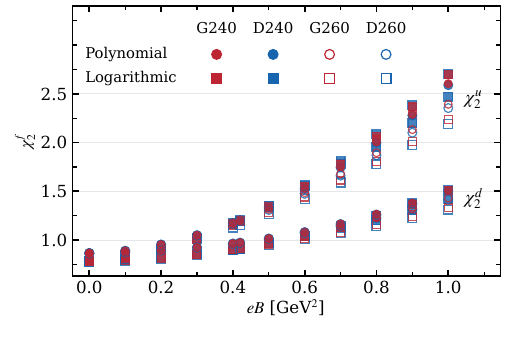}
\caption{Flavor variances at $\mu_B=0$, $\tau=1.3$ and the central value of $c$ for each calibration. Where two inflections occur, both temperature scales are shown.}
\label{fig:zero-flavor}
\end{minipage}\par\medskip

\newpage
Figure~\ref{fig:zero-flavor} separates the flavor variances at $\tau=1.3$. They coincide at zero field. At every nonzero field shown, $\chi_2^u$ exceeds $\chi_2^d$ in all eight combinations, including G240 with the logarithmic potential. At the largest fields, the splitting exceeds the spread among calibrations for either flavor.

\subsection{Scalar reference for the mixed fourth derivative}
\label{sec:scalar-reference}
Do the scalar correlation $S=R^S_{ud}/\Lambda^2$ and the mixed density response $D=\chi_{22}^{ud}$ weaken together as the system heats up? Figure~\ref{fig:responses} compares them at matched $\tau$.

The upper panels show $\mathcal O_{\rm disc}=100m^2(\chi_\sigma-\chi_\delta)/f_K^4$, with $f_K=112.5$ MeV. Since $\chi_\sigma-\chi_\delta=2R^S_{ud}$, this quantity differs from $S$ by a constant factor within each calibration.

\clearpage
\begin{widefigurehere}
\includegraphics[width=\textwidth]{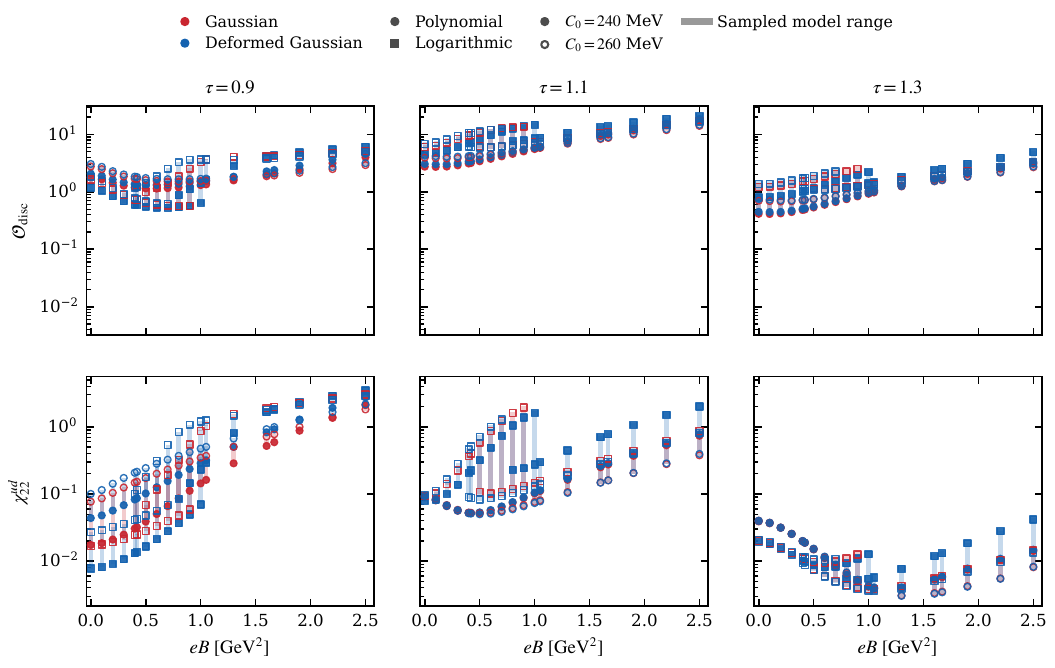}
\caption{Scalar cross-flavor response and mixed fourth-order density susceptibility at matched $\tau$. Points use the central value of $c$. Vertical segments span the retained states over the values of $c$ considered for each interaction and Polyakov potential.}\label{fig:responses}
\end{widefigurehere}

On the low-temperature slice at $\tau=0.9$, the field enhances the mixed density susceptibility more strongly than the scalar correlation. Heating through the transition separates the two responses further. At $eB=2.51\,\mathrm{GeV}^2$, the D260 logarithmic calibration gives a falling mixed density response and a growing scalar response. The topological susceptibility also falls in this calibration, as discussed in Appendix~\ref{app:topology}.

Equations~\eqref{eq:response} and~\eqref{eq:mixedfeedback} express both responses in terms of the inverse curvature $K=\widehat H^{-1}$. The scalar source $j_f$ couples to $\bar q_f q_f$ and gives the vector $w_f^S=\widehat\Omega_{(j_f/\Lambda)X}$. For the density response $w_f^D=v_f$ measures how the flavor variance depends on the fields. A direction of small curvature enhances a cross-flavor correlation only to the extent that both flavor vectors project onto it. The mass and density sources can have very different projections.

For either channel $C=S,D$, we separate the magnitude of the response from the alignment of the two flavor vectors,
\begin{align}
 G^C_{fg}&=(w_f^C)^{\mathsf T}K w_g^C,\qquad
 C=G^C_{ud}=A_C\rho_C,\notag\\
 A_C&=\sqrt{G^C_{uu}G^C_{dd}},\qquad
 \rho_C=\frac{G^C_{ud}}{A_C}.
 \label{eq:strengthoverlap}
\end{align}
Here $A_C$ is the product of the two vector lengths in the metric defined by $K$, and $\rho_C$ is their signed overlap. Between two states with $D,S>0$,
\begin{equation}
 \Delta\ln(D/S)=\Delta\ln(A_D/A_S)+\Delta\ln(\rho_D/\rho_S).
 \label{eq:geometrychange}
\end{equation}
The first term measures how the strengths of the density and mass responses change relative to each other. The second measures the change in their relative alignment. Thus $D/S$ can fall even when the two flavor vectors remain closely aligned in both channels. Figure~\ref{fig:sourceAttribution} separates the two contributions. At finite density the comparison with $S$ uses the full fourth derivative in Eq.~\eqref{eq:directional}.

\onecolumngrid
\clearpage
\begin{widefigurehere}
\includegraphics[width=.98\textwidth]{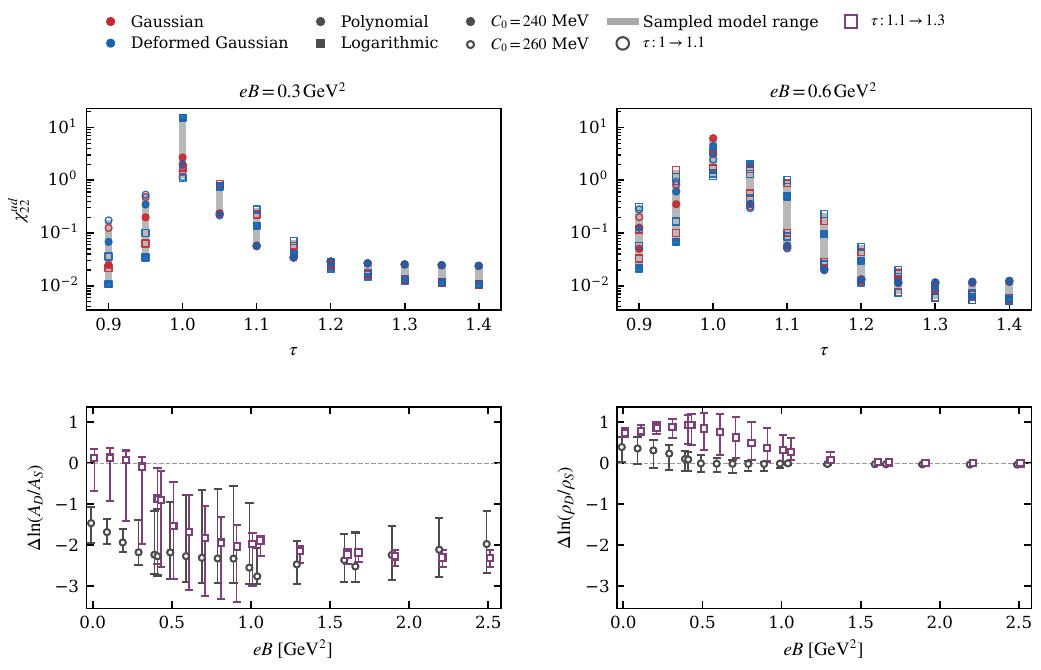}
\caption{Mixed fourth derivative at the two fields used in the pressure comparison (top) and changes of the relative magnitude and overlap (bottom). Gray segments span the retained states, including separate pure phases. The lower panels give medians and ranges on a common scale for $\tau=1\to1.1$ and $1.1\to1.3$. For the first interval, each pure phase at coexistence is treated separately. Points are offset horizontally for readability.}\label{fig:sourceAttribution}
\end{widefigurehere}

\subsection{Magnitude and overlap of the flavor responses}
We pair the retained states at $\tau=1$ and $1.1$ for each transition temperature. At coexistence we start from each pure phase separately. The decrease in $D/S$ comes chiefly from the change in relative magnitude in Eq.~\eqref{eq:geometrychange}. At the fields used in the pressure comparison, the magnitude of the scalar response can grow faster than that of the density response.

For D260 with the logarithmic potential at $eB=2.51\,\mathrm{GeV}^2$, the density response vectors shorten and the scalar response vectors grow, with little change in their relative overlap. Both changes lower $D/S$. Equation~\eqref{eq:geometrychange} compares these quantities on the equilibrium backgrounds. Appendix~\ref{app:endpoint-exchange} separately exchanges source vertices and curvatures between the two states to examine the origin of the change in each choice of field coordinates.

Farther above the transition, from $\tau=1.1$ to $1.3$, both contractions decrease throughout the resolved sample. At zero and weaker fields the ratio can rise when the relative overlap grows enough to dominate the magnitude term. The ratio continues to fall at the resolved strong-field points. The mixed fourth derivative at the two finite fields in Fig.~\ref{fig:sourceAttribution} provides a prediction for independent light-flavor pressure derivatives. Close to the transition, the spread includes the different responses of the two pure phases.

\subsection{Baryon cumulants and the quadratic flavor splitting}\label{sec:baryon}
In Eq.~\eqref{eq:flavorbaryon}, the signed mixed contribution to the baryon fourth cumulant is $6\chi_{22}^{ud}/81$. The diagonal contribution is $\chi_4^B-6\chi_{22}^{ud}/81$ and includes both the fixed-background response and the relaxation of the fields. At the two fields shared with the lattice pressure data, all the displayed model totals are positive at $\tau=1.1$ and $1.3$. The mixed term contributes a smaller share at the higher temperature as the density coupling through the equilibrium fields weakens. Near a zero of the total, the signed terms retain their meaning even when the fraction becomes sensitive to cancellation.

\clearpage
\begin{widefigurehere}
\centering
\includegraphics[width=\textwidth]{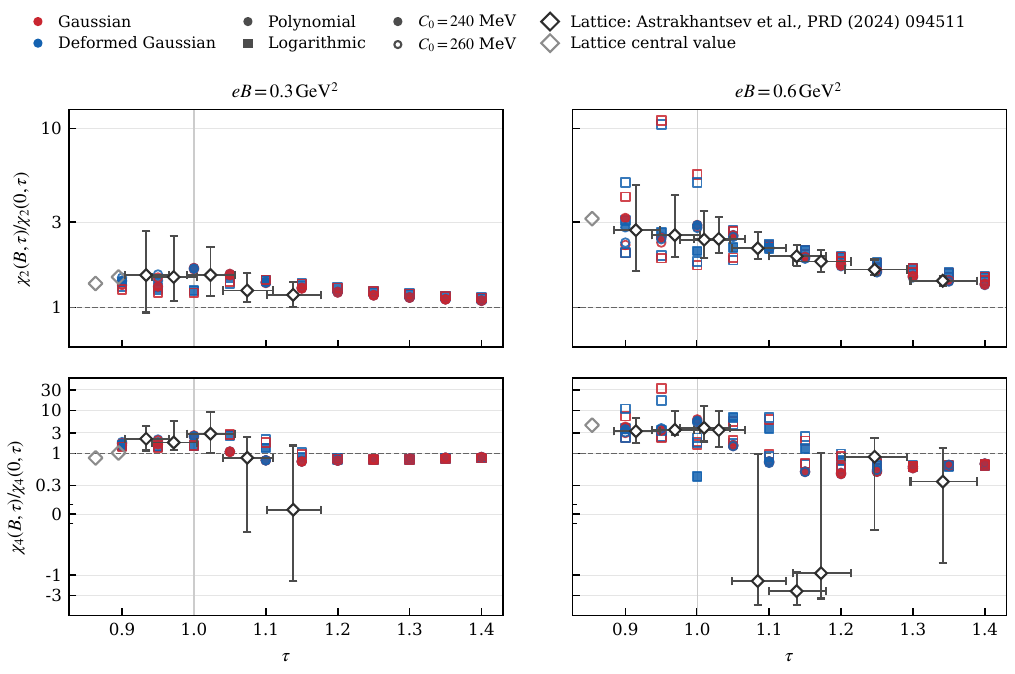}
\caption{Magnetic-field dependence of the pressure derivatives for a common light-quark chemical potential, normalized to the zero-field values at equal $\tau$. Lattice ranges include the thermal-scale and derivative uncertainties. Pale diamonds give central values when the lattice tables do not cover the full temperature interval. We omit ratios when coexistence makes the model denominator ambiguous. The ordinates are linear near zero and logarithmic at larger magnitudes.}\label{fig:lattice-pressure}
\end{widefigurehere}

\par\medskip\noindent\begin{minipage}{\columnwidth}
\makeatletter\def\@captype{figure}\makeatother
\centering
\includegraphics[width=\linewidth]{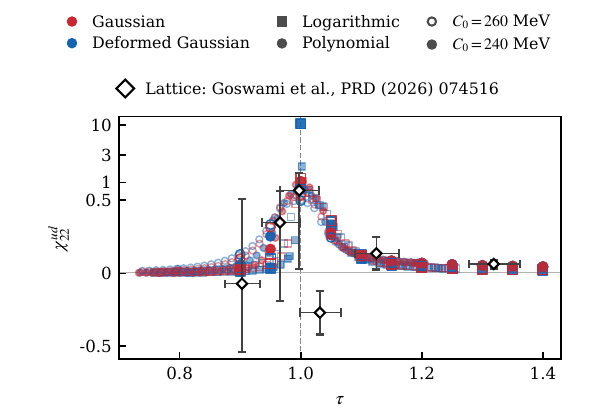}
\caption{Zero-field mixed susceptibility $\chi_{22}^{ud}$. Vertical lattice bars show reported uncertainties. Horizontal bars give the chiral-scale range. Large model symbols mark the matched temperatures. The ordinate is linear near zero.}\label{fig:jlqcdud}
\end{minipage}\par\medskip

At $\mu_B=0$ in the real-loop prescription, the quadratic ratio $\chi_{11}^{BQ}/\chi_2^Q=(2\chi_2^u-\chi_2^d)/(4\chi_2^u+\chi_2^d)$ follows the relative up- and down-quark variances. It exceeds the two-flavor zero-field value $1/5$ at the sampled nonzero fields. A field-induced imbalance of the individual occupations can therefore persist as the mixed fourth-order response weakens.

\subsection{Comparison with lattice QCD}\label{sec:lattice}

The lattice pressure derivatives follow $\mu_u=\mu_d=\mu_B/3$ at $\mu_s=0$. At nonzero field we use the continuum coefficients $2!c_2$ and $4!c_4$ from physical-mass $2+1$-flavor staggered ensembles~\cite{Astrakhantsev:2024mat}. At zero field we take the same source projection of the flavor susceptibilities of Ref.~\cite{DElia:2017flav}. The latter were obtained mainly at $N_\tau=8$, so their cutoff effects affect the relative normalization in Fig.~\ref{fig:lattice-pressure}. We match $\tau$ using each calculation's chiral scale at its own field. For the lattice we use the physical-mass continuum condensate band of Ref.~\cite{Bali:2011qj}. Appendix~\ref{app:abs-pressure} gives the unnormalized comparison and the temperature coverage.
\begin{equation}
M_n(B,\tau)=
\frac{\chi_n^B(B,\tau T_{\rm tr}(B))}
     {\chi_n^B(0,\tau T_{\rm tr}(0))},\qquad n=2,4.
\label{eq:magneticratio}
\end{equation}
\clearpage

Each denominator uses the zero-field scale. At vanishing chemical potentials, physical-mass JLQCD ensembles give negative central values for the covariance $\chi_{11}^{ud}=\chi_{110}^{uds}$ near the crossover~\cite{Goswami:2026mdwf}. It contributes to the lattice baryon variance but vanishes in the real-loop model because each flavor determinant is even in its own chemical potential.

At both fields, the absolute baryon variance approaches the lattice central values as $\tau$ rises from $0.9$ to $1.1$. The logarithm of the positive model-to-lattice ratio is the sum of $\ln[\chi_2^{B,\rm mod}(0)/\chi_2^{B,\rm latt}(0)]$ and $\ln(M_2^{\rm mod}/M_2^{\rm latt})$. At matched $\tau$, the rise in the zero-field term outweighs the change in the magnetic term across the resolved pairs. The lattice ordering $\chi_2^u>\chi_2^d$ at nonzero field~\cite{Ding:2025charges} also agrees with the model.

At $eB=0.6\,\mathrm{GeV}^2$, both $\chi_4^B$ and $M_4$ approach the lattice central values from $\tau=1.1$ to $1.3$. The lattice bands overlap zero at the lower temperatures. At $\tau=1.3$ we use the central lattice scale because the full temperature band extends beyond the data. In the model, collective relaxation falls rapidly relative to the fixed-background term over this interval. The lattice pressure constrains their sum. At $\tau=1.4$, beyond the lattice range, every displayed calibration gives $M_2>1$ and $M_4<1$ at both fields.

Figure~\ref{fig:jlqcdud} compares the zero-field $\chi_{22}^{ud}$ with physical-mass JLQCD domain-wall results at $N_\tau=12$, using $T_{\rm pc}=155(5)$ MeV for the lattice~\cite{Goswami:2026mdwf}. Above the crossover, one lattice estimate has a negative central value with a large uncertainty, while the model gives positive values.

\FloatBarrier
\section{Fluctuations at finite baryon density}
\label{sec:finite}

\subsection{Chiral phase structure}
Figure~\ref{fig:phase} shows all seven retained calibrations at the central value of $c$. At fixed low $T$, stronger fields typically shift coexistence to lower $\mu_B$. Endpoint coordinates depend on the calibration and can vary nonmonotonically with field. At zero field, G240 and G260 with the polynomial potential give endpoints near $\mu_B=424$ and $586$ MeV, respectively. For G240 with this potential, raising the field to $eB=0.2\,\mathrm{GeV}^2$ lowers the endpoint chemical potential and slightly raises its temperature.

\begin{widefigurehere}
\centering
\includegraphics[width=.94\textwidth]{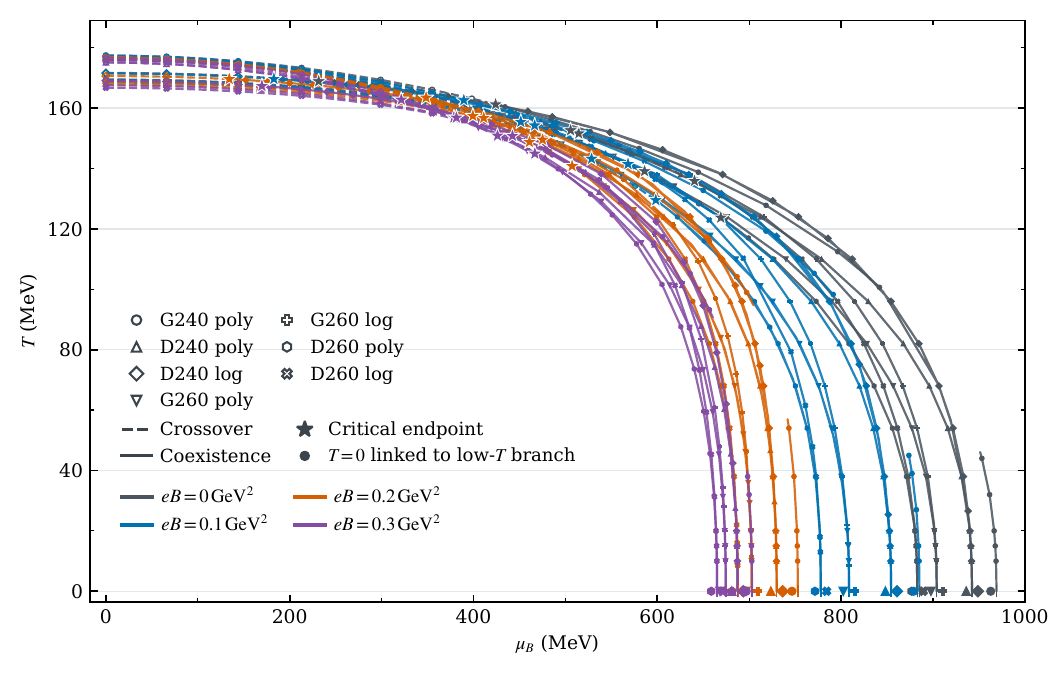}
\caption{Phase diagram in the $T$--$\mu_B$ plane. Colors denote fields and symbols denote calibrations. At $T=0$, polynomial and logarithmic symbols are offset to the left and right, respectively. Dashed lines trace condensate inflections, solid lines trace coexistence, and stars mark critical endpoints. At each field, the coexistence line can be followed from the endpoint to $T=0$ for six of the seven calibrations. For G240 with the polynomial potential, the low- and high-temperature segments are resolved separately.}
\label{fig:phase}
\end{widefigurehere}

\clearpage

\begin{widefigurehere}
\centering
\includegraphics[width=\textwidth]{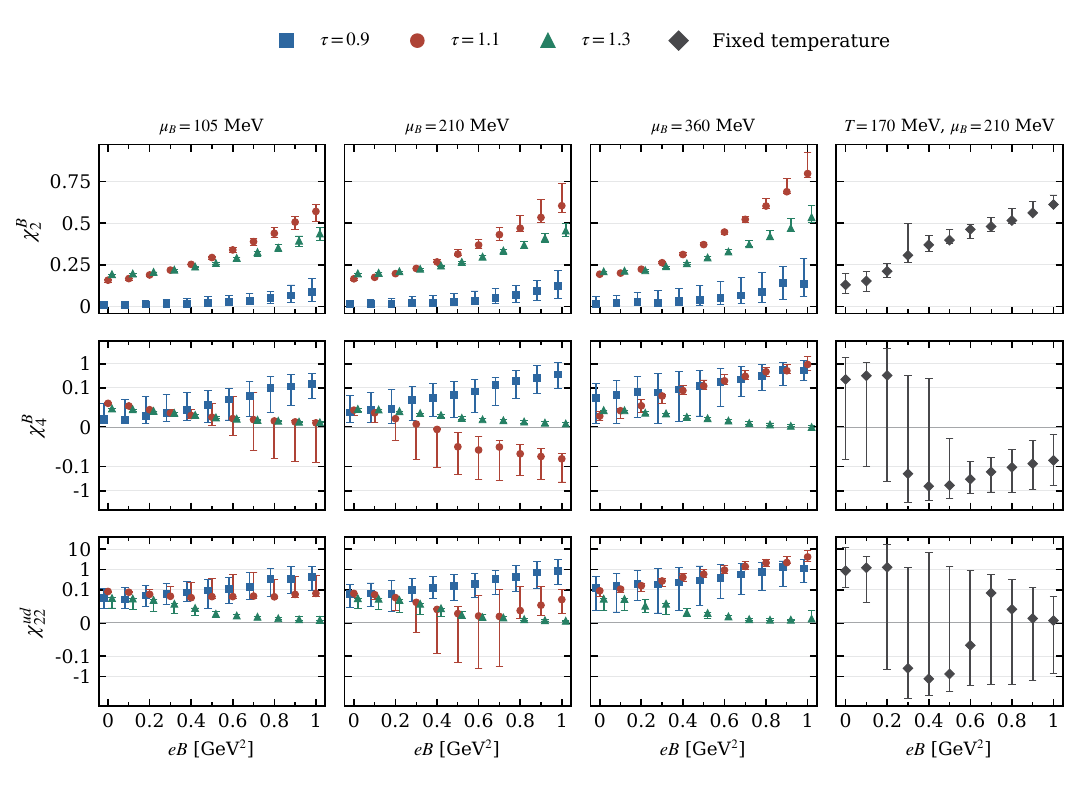}
\caption{Baryon variance, baryon fourth susceptibility, and mixed light-flavor fourth susceptibility. Rows give $\chi_2^B$, $\chi_4^B$, and $\chi_{22}^{ud}$. The first three columns compare states at the same $\tau$ at $\mu_B=105$, $210$, and $360$ MeV, respectively. The last uses $T=170$ MeV and $\mu_B=210$ MeV. The magnetic-field grid has a spacing of $0.1\,\mathrm{GeV}^2$. Each crossover or coexistence temperature defines its own scale for $\tau$. Symbols and bars give the median and range over the retained states at the central value of $c$ at each field. In the fixed-temperature column, the G240 polynomial state at $eB=0.3\,\mathrm{GeV}^2$ contributes only to $\chi_2^B$. Horizontal offsets distinguish the values of $\tau$. The quartic axes are linear near zero and logarithmic at larger magnitudes.}
\label{fig:finite-tensor}
\end{widefigurehere}

We locate an endpoint by joining the coexistence solutions to the crossover branch at higher temperature and checking for a small curvature eigenvalue and a decreasing discontinuity in the order parameter on approach from the coexistence side. The G240 polynomial diagram includes a zero-temperature coexistence solution and a separate warmer segment. The same real Polyakov-loop prescription is used for the homogeneous model at each field.

\subsection{Second and fourth derivatives at finite density}
\label{sec:finite-derivatives}
Changing the field at fixed $T$ can move the system across the transition. Figure~\ref{fig:finite-tensor} compares the magnetic response at fixed $T$ and at matched $\tau$ for the central value of $c$. The baryon variance includes the off-diagonal covariance in Eq.~\eqref{eq:flavor-covariance}. At $T=170$ MeV and $\mu_B=210$ MeV, the up-quark variance exceeds the down-quark variance throughout the sampled nonzero fields. At $eB=0.5\,\mathrm{GeV}^2$, the diagonal fourth derivatives have the opposite ordering.

At finite density the baryon projection in Eq.~\eqref{eq:flavorbaryon} includes $\chi_{31}^{ud}$ and $\chi_{13}^{ud}$, both of which have odd derivative orders in each flavor. On the G240 polynomial branch at $T=170$ MeV, $\mu_B=150$ MeV, and $eB=1\,\mathrm{GeV}^2$, the terms even in both sources give a small positive sum. Including the two odd-order terms makes $\chi_4^B$ negative.

\clearpage

\begin{widefigurehere}
\centering
\includegraphics[width=\textwidth]{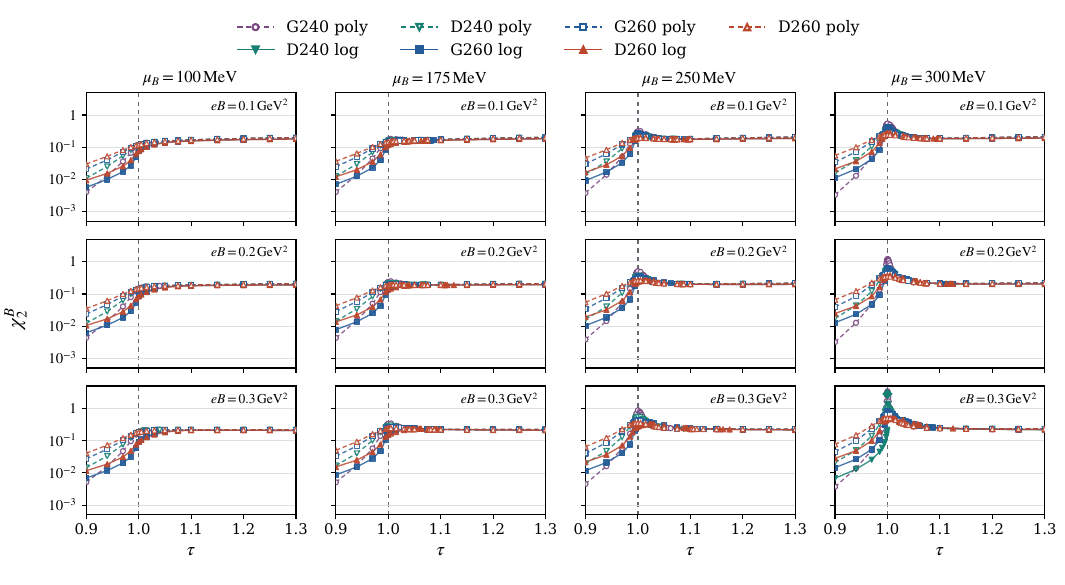}
\caption{Baryon variance $\chi_2^B$ at the central value of $c$. Each curve uses the transition temperature of its own calibration, field, and chemical potential. The vertical dashed line marks $\tau=1$. Diamonds mark coexistence. Lines connect adjacent resolved points on the same branch. Profiles with unresolved transition temperatures are omitted.}
\label{fig:thermal-chi2}
\par\vspace{.6\baselineskip}
\includegraphics[width=\textwidth]{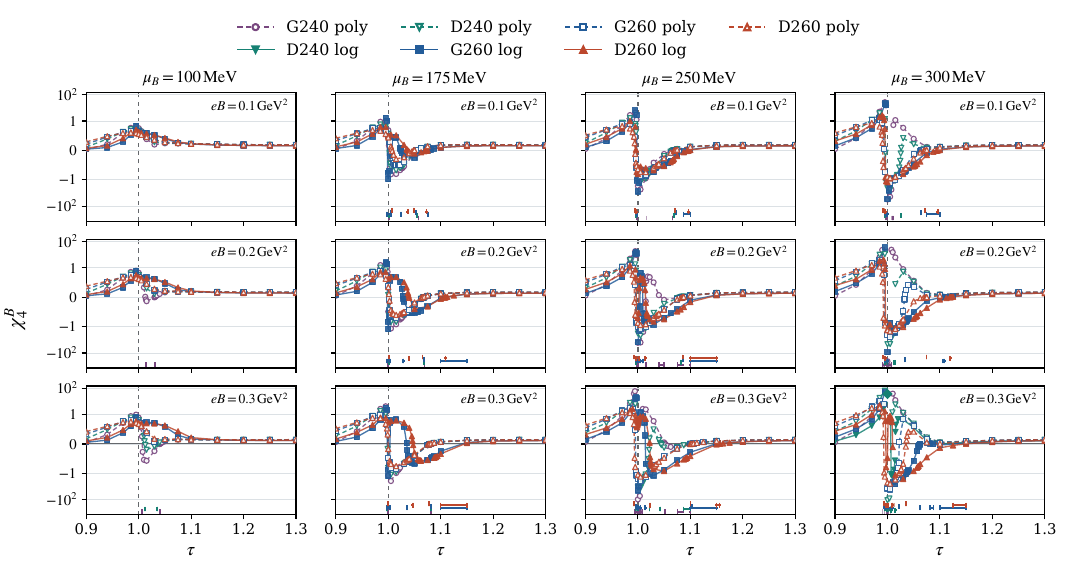}
\caption{Baryon fourth-order susceptibility $\chi_4^B$ for the profiles with resolved transition temperatures in Fig.~\ref{fig:thermal-chi2}. The vertical axis is linear near zero and logarithmic at larger magnitudes. Bars at the bottom delimit verified zero intervals on a continuous branch. Short ticks mark unresolved signs, and diamonds mark coexistence.}
\label{fig:thermal-chi4}
\end{widefigurehere}

\clearpage

\begin{widefigurehere}
\includegraphics[width=\textwidth]{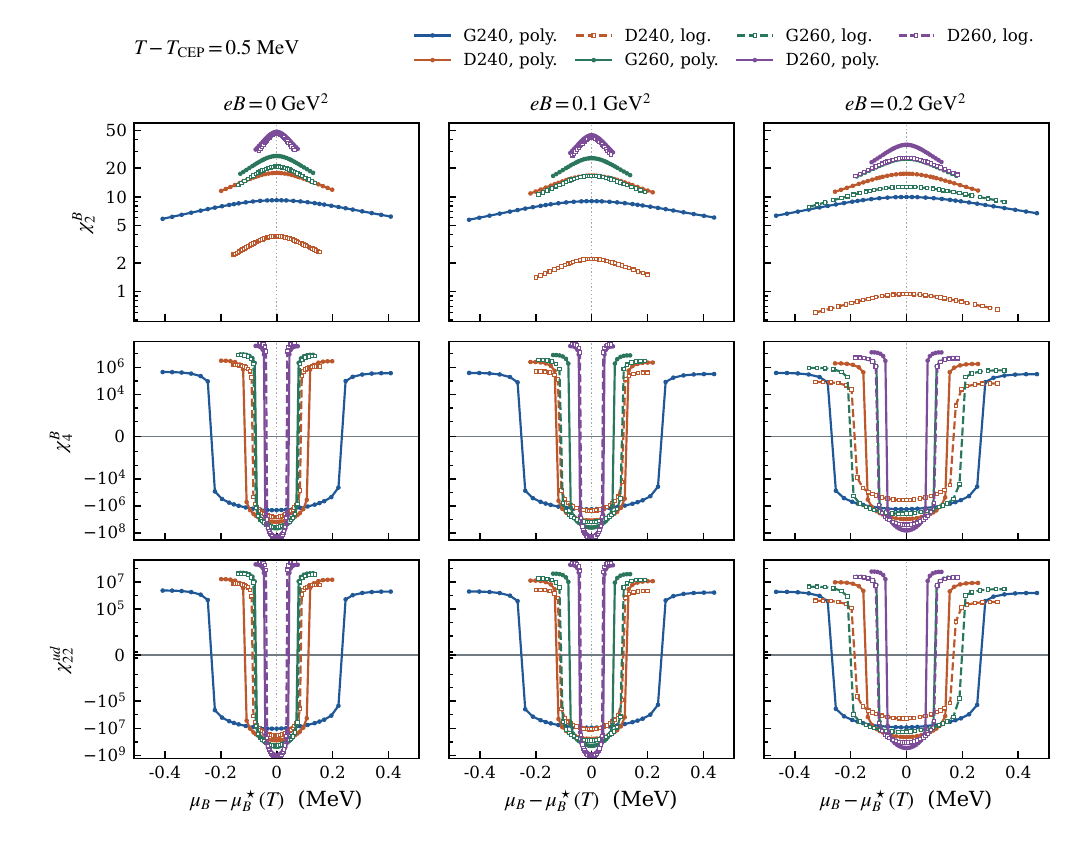}
\caption{Baryon variance $\chi_2^B$, baryon fourth-order susceptibility $\chi_4^B$, and mixed light-flavor susceptibility $\chi_{22}^{ud}$ on isotherms at $T-T_{\rm CEP}=0.5$ MeV above the model critical endpoints (CEPs), at the central value of $c$. The horizontal coordinate is the baryon chemical potential relative to the variance maximum on each isotherm. Markers give calculated values. Lines join neighboring points on a continuous branch. The first row uses a logarithmic scale. The fourth-order axes are linear near zero and logarithmic at larger magnitudes.}
\label{fig:cep-profiles}
\end{widefigurehere}
\begin{figure*}[t]
\centering
\includegraphics[width=\textwidth]{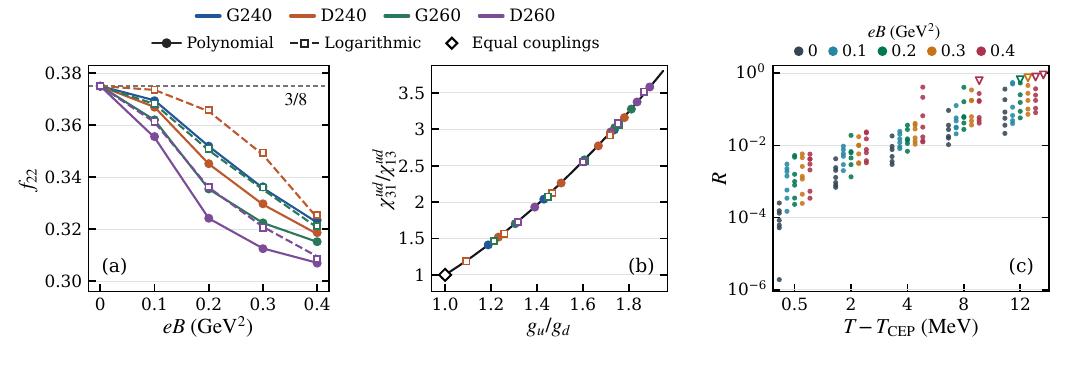}
\caption{Flavor composition at the baryon variance maxima. Panels (a) and (b) use $T-T_{\rm CEP}=0.5$ MeV. (a) Mixed share $f_{22}$ from the full tensor. Lines connect the values from Eq.~\eqref{eq:share} using the endpoint couplings. (b) Ratio of the odd mixed derivatives. The curve gives $(g_u/g_d)^2$ and the diamond marks equal couplings. (c) Relative residual $R$ at resolved peaks, with horizontal offsets for clarity. Open triangles mark nonzero fields where $|\chi_{31}^{ud}|<|\chi_{13}^{ud}|$.}
\label{fig:projection}
\end{figure*}

\subsection{Temperature dependence of the sign changes}
\label{sec:thermal-sign}
Figures~\ref{fig:thermal-chi2} and \ref{fig:thermal-chi4} show how the equilibrium susceptibilities vary with temperature at fixed $\mu_B$ and $eB$. The baryon variance stays positive at the resolved points and develops a pronounced peak in some calibrations. Where both orders are resolved, the sign of the fourth-to-second ratio follows that of $\chi_4^B$.

At the lowest chemical potential in Fig.~\ref{fig:thermal-chi4}, a few calibrations show a sign change near the transition. In the G240 polynomial case at $eB=0.2\,\mathrm{GeV}^2$ and $\mu_B=100$ MeV, $\chi_4^B$ turns negative above the inflection while $\chi_{22}^{ud}$ stays positive on both sides of this crossing. A sign change of the baryon derivative can thus occur well away from the endpoint. At higher chemical potentials, sign changes near the transition become more common in both channels.

In the lowest-$\mu_B$ G240 polynomial curves, raising $eB$ from $0.2$ to $0.3\,\mathrm{GeV}^2$ brings the first positive-to-negative crossing of $\chi_4^B$ closer to the condensate inflection. In the D260 curves at $\mu_B=250$ MeV and the largest field shown, the two Polyakov potentials place the first such crossing of $\chi_4^B$ on opposite sides of the inflection. The first positive-to-negative crossing of $\chi_{22}^{ud}$ lies below the inflection for both potentials.

\subsection{Baryon fluctuations near the critical endpoints}
\label{sec:critical-flavors}
The temperature scans locate the sign changes relative to the condensate inflection. To relate them to the baryon variance, we now hold $T$ and $eB$ fixed and vary $\mu_B$ along the equilibrium branch above each model critical endpoint. Figure~\ref{fig:cep-profiles} compares isotherms at the same temperature offset from their respective endpoints, centered at the variance maximum $\mu_B^\star(T)$.

At fixed $T$ and $eB$, the baryon derivatives obey
\begin{equation}
 \chi_4^B = T^2\,\frac{\partial^2\chi_2^B}{\partial\mu_B^2}.
 \label{eq:baryon-variance-curvature}
\end{equation}
The negative $\chi_4^B$ at a smooth, nondegenerate maximum reflects the downward curvature of the variance. In Fig.~\ref{fig:cep-profiles}, the outer flanks bend upward, as in earlier PNJL calculations~\cite{Fu:2010critical}. Along the separate sequences of resolved isotherms approaching the model endpoints, the maxima rise and the sampled fourth-order minima deepen. The variance peaks narrow as measured by their curvature and by their width at $90\%$ of peak height where both crossings are resolved. At the common offset in Fig.~\ref{fig:cep-profiles}, raising the field markedly lowers the D240 logarithmic peak, while the G240 polynomial peak changes relatively little. These peak heights and widths characterize the homogeneous mean-field branches.

The mixed derivative supplies a separate test. In Fig.~\ref{fig:cep-profiles}, $\chi_{22}^{ud}$ is negative at every peak and positive on both outer flanks. Its two zero crossings lie in the same sampling intervals as those of $\chi_4^B$. This coincidence contrasts with the low-density temperature scan in Sec.~\ref{sec:thermal-sign}.

\subsection{Flavor composition of the variance peaks}
\label{sec:peak-composition}
How much of the negative $\chi_4^B$ at a variance peak comes from $\chi_{22}^{ud}$? Figure~\ref{fig:projection}(a) follows the peaks at $T-T_{\rm CEP}=0.5$ MeV up to $eB=0.4\,\mathrm{GeV}^2$ for the central value of $c$. In all seven calibrations the mixed share starts near $3/8$ at zero field and falls with increasing field.

To understand this pattern, we examine the curvature $H_z$ of the static potential at each endpoint. On both integration grids two eigenvalues are positive and one is consistent with zero. The latter defines the static soft mode. A displacement $\varphi$ along its unit eigenvector $\bm e$ has no quadratic cost at the endpoint. The real-time dynamics also involves conserved densities~\cite{Fujii:2004hydro}. The term in $F$ linear in both $\varphi$ and the source displacements is
\begin{equation}
 \varphi\,(g_u\delta z_u+g_d\delta z_d),\qquad
 g_f=\bm e^{\mathsf T} F_{Xz_f}\big|_{\rm CEP}.
 \label{eq:softsource}
\end{equation}
The other fields decouple from $\varphi$ at quadratic order in this basis. As the soft eigenvalue $\lambda$ approaches zero on the stable branch, the corresponding term in Eq.~\eqref{eq:flavor-covariance} grows as $g_f g_{f'}/\lambda$. A baryon source probes the sum of the couplings and an isospin source their difference.

If the same source combination dominates the fourth derivatives, the chain rule gives
\begin{equation}
 \chi_{4-i,i}^{ud}\simeq A\,g_u^{4-i}g_d^i,\qquad i=0,\ldots,4 .
 \label{eq:rankone}
\end{equation}
The common amplitude $A$ cancels from the mixed share in Eq.~\eqref{eq:flavorbaryon} at peaks with $\chi_4^B\ne0$,
\begin{equation}
 f_{22}\equiv \frac{6\chi_{22}^{ud}}{81\chi_4^B}
 \simeq \frac{6g_u^2g_d^2}{(g_u+g_d)^4}.
 \label{eq:share}
\end{equation}
At zero field an isoscalar soft mode couples equally to both flavors. All sixteen ordered derivatives then have the same leading term, and six contain two labels of each flavor, giving $6/16=3/8$. Flavor exchange symmetry alone leaves $\chi_{22}^{ud}$ independent of the diagonal and odd mixed derivatives.

The unequal quark charges break this symmetry. The projection in Eq.~\eqref{eq:softsource} fixes $g_u/g_d$ independently of the fourth derivatives. For couplings of the same sign, $4g_ug_d\leq(g_u+g_d)^2$. As $g_u/g_d$ grows from unity, Eq.~\eqref{eq:share} therefore predicts a smaller mixed share. Interchanging the couplings leaves $f_{22}$ unchanged but inverts $\chi_{31}^{ud}/\chi_{13}^{ud}\simeq(g_u/g_d)^2$. At every nonzero field in Fig.~\ref{fig:projection}(b), both odd mixed derivatives are negative and $|\chi_{31}^{ud}|>|\chi_{13}^{ud}|$. Their ratio follows the prediction for stronger coupling to the up-quark source.

To test Eq.~\eqref{eq:rankone} against the full tensor $\mathcal X$ of fourth derivatives, we fix the direction at the endpoint and fit only the amplitude at each peak. The relative residual is
\begin{equation}
 R=\min_A\frac{\|\mathcal X-A\,\bm g^{\otimes 4}\|_F}{\|\mathcal X\|_F},
 \qquad \bm g=(g_u,g_d).
 \label{eq:residual}
\end{equation}
In the Frobenius norm, $\chi_{4-i,i}^{ud}$ occurs $\binom{4}{i}$ times. At the common offset of $0.5$ MeV, we also reconstruct the tensor from Eq.~\eqref{eq:directional} along five directions in the flavor plane. The two determinations agree to within $10^{-4}$ in relative norm. For every field and calibration $R$ stays below $0.006$. At nonzero field, setting the couplings equal or interchanging them raises $R$ above $0.08$ even after refitting the amplitude.

In Fig.~\ref{fig:projection}(c), $R$ decreases toward the endpoint wherever several peaks are resolved at fixed field and calibration. Farther away, the regular pressure and other source dependences can contribute appreciably. The odd derivatives can reverse their ordering, as in G240 with the polynomial potential and D240 with the logarithmic potential. The large residuals there show why the ratio ceases to measure the endpoint couplings. For the latter calibration some warmer isotherms have no resolved interior maximum in the range scanned.

\subsection{Freeze-out and the STAR comparison}
\label{sec:experiment}
We compare the equilibrium variance with the lattice-informed 4D-TExS equation of state using the freeze-out coordinates from the Vovchenko yield fit tabulated in Ref.~\cite{Pihan:2026baryon}. Equation~\eqref{eq:reduced_freezeout} aligns the thermal scales at each baryon chemical potential so that the two descriptions sample the same reduced distance from their respective crossovers. We use zero field as the reference for central Au+Au collisions. The finite-field calculations quantify the response along the same trajectory at prescribed uniform fields. The model contains two light quarks with equal chemical potentials. The reference equation of state imposes electric-charge and strangeness constraints.

\begin{widefigurehere}
\includegraphics[width=\textwidth]{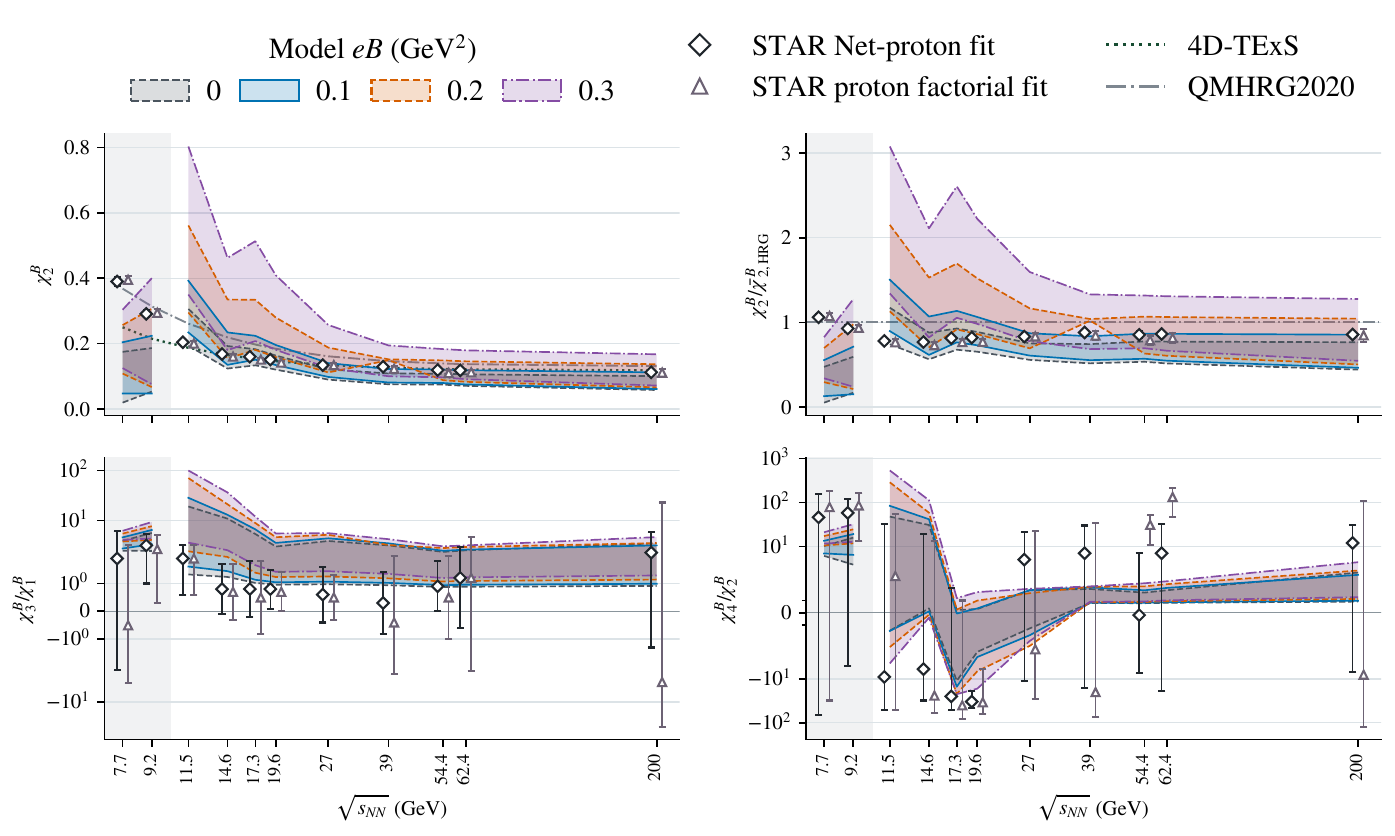}
\caption{Net-baryon responses along the freeze-out trajectory. Markers and bars show the medians and marginal $68\%$ intervals inferred by Pihan et al.\ from two fits to STAR proton data. Each band shows the minimum and maximum over the retained model results at the central value of $c$. The comparison matches $\mu_B$ and $T/T_\chi$ using the zero-field QCD crossover temperature as the reference. The finite-field bands show sensitivity to a prescribed field. Gray shading marks the energies where this temperature is estimated by Pad\'e continuation.}
\label{fig:pihan}
\end{widefigurehere}

The net-proton number measured by STAR is a proxy for net baryon number, which also includes contributions from neutrons and other baryons. We compare our results with the net-baryon responses that Pihan et al.~\cite{Pihan:2026baryon} inferred from separate fits to net-proton cumulant ratios and proton factorial cumulant ratios. Both fits account for the proton and antiproton fractions, the STAR acceptance, and global baryon-number conservation. In Fig.~\ref{fig:pihan} the zero-field variance band overlaps both sets of intervals at several intermediate energies. At higher energies the overlap is confined to some intervals from the factorial-cumulant fit. At the highest energy the model band lies slightly below both intervals for the chosen temperature mapping. The shortfall is larger at the low-energy end. Prescribed fields can raise the variance above the inferred intervals at intermediate energies. The third-to-first ratio often exceeds the inferred central values, and the fourth-to-second ratio lies above the most negative central values. Several of the latter intervals are broad.

\section{Conclusions and outlook}
\label{sec:conclusion}
We used independent light-quark sources to track how flavor correlations contribute to baryon-number fluctuations from the zero-density crossover to the vicinity of model critical endpoints. At $\mu_B=0$, the shared scalar and color fields transmit the response between the two light-flavor sources. As the system heats through the crossover, the mixed number susceptibility falls relative to the scalar cross-flavor response. Figure~\ref{fig:sourceAttribution} traces this change mainly to the relative magnitudes of the two responses. The finite-field ordering of the individual variances in Fig.~\ref{fig:zero-flavor} agrees with the lattice ordering.

At finite density, the mixed derivatives that are odd in each flavor enter the baryon projection in Eq.~\eqref{eq:flavorbaryon}. For the G240 polynomial branch discussed in Sec.~\ref{sec:finite-derivatives}, their contribution makes the fourth-order baryon susceptibility negative. In the temperature scans of Fig.~\ref{fig:thermal-chi4}, sign changes become more common as the chemical potential rises from the lowest value shown. The first positive-to-negative crossing shifts relative to the condensate inflection with field and choice of Polyakov potential.

The flavor content distinguishes two settings in which the fourth-order baryon susceptibility turns negative. In the low-density crossover example, the mixed derivative stays positive as $\chi_4^B$ crosses zero. Near each model endpoint in Fig.~\ref{fig:cep-profiles}, the two fourth derivatives change sign in the same intervals on either side of the variance peak. The peak curvature fixes the sign of the baryon derivative there. Independent flavor sources reveal how the two quark species contribute to it.

Near the model endpoints, a single soft direction extracted from the static potential describes the relative magnitudes of all five fourth-order flavor derivatives at the variance peaks in Fig.~\ref{fig:projection}. At zero field, equal couplings give the limiting share $3/8$ because six of the sixteen ordered derivatives contain two labels of each flavor. The field shifts the balance toward the up-quark source in all seven calibrations. The falling mixed share measures the imbalance, while the larger magnitude of $\chi_{31}^{ud}$ relative to $\chi_{13}^{ud}$ identifies its direction.

At matched $\tau$, the quadratic response approaches the lattice results on heating through the crossover in Fig.~\ref{fig:abs-press}. Most of the improvement comes from the zero-field value. The fourth derivative depends more sensitively on field and temperature. The zero-field mixed susceptibility remains positive where a high-temperature JLQCD central value is negative in Fig.~\ref{fig:jlqcdud}.

Along the freeze-out trajectory, the zero-field baryon variance band overlaps the values inferred from STAR data at several intermediate beam energies. At higher energies the overlap depends on the fit in Fig.~\ref{fig:pihan} and on the thermal scale used to map freeze-out onto the chiral crossover. The low-energy variance and the most negative fourth-to-second ratios remain difficult to reproduce.

Our choice of a single color angle sets the imaginary part of the traced Polyakov loop to zero. This approximation may become less reliable at high baryon density and could contribute to the discrepancies with the net-baryon fluctuations inferred from STAR data at low beam energies. To assess its impact, we could solve for both independent color angles self-consistently at a complex saddle point and recalculate the fluctuations along the same freeze-out trajectory. Independent light-flavor derivatives on the same lattice ensembles could test how the mixed and diagonal contributions evolve through the crossover. Extending the calculation to a dynamical strange quark would allow us to follow the flavor projection under the charge and strangeness constraints of heavy-ion matter. A remaining question is how much of this correlation survives the expansion. Following diffusion and hadronization in a time-dependent magnetic field would connect the equilibrium correlations to the beam-energy and acceptance dependence of measured proton cumulants.

\begin{acknowledgments}
This work is supported by the National Key Research and Development Program of China (Contract No.~2022YFA1604900), the National Natural Science Foundation of China (Grant Nos.~12435009, 12275104, and 12605222), the Startup Research Fund of Henan Academy of Sciences (No.~231820058), the High-level Achievements Reward and Cultivation Projects (No.~20252320001), the Basic Research Fund of Henan Academy of Sciences (No.~20260620005), the Key Laboratory of Quark and Lepton Physics (Contract No.~QLPL2025P01), the THERS Make New Standards Program for the Next Generation Researchers at Nagoya University (No.~2562409026), and the Fundamental Research Funds for the Central Universities (No.~2026CXGR050).
\end{acknowledgments}

\appendix
\section{Thermodynamic profiles and magnetic transition scales}
\label{app:thermodynamic-calibration}
\subsection{Thermodynamic profiles}
\begin{widefigurehere}
\centering
\includegraphics[width=\textwidth]{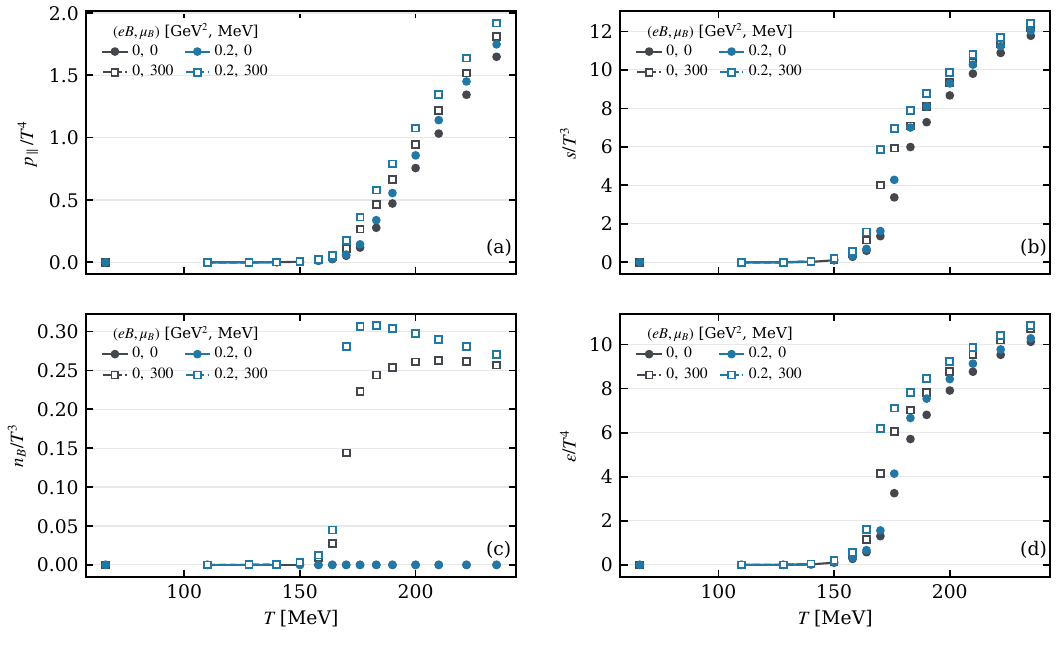}
\caption{Matter pressure, entropy, baryon density, and energy density for the G240 calibration with the polynomial Polyakov potential. Each legend gives the field and baryon chemical potential. Lines join adjacent states when the branch continuation is resolved.}
\label{fig:eos-slices}
\end{widefigurehere}

The pressure and energy density in Fig.~\ref{fig:eos-slices} increase as the condensate falls and thermal quark occupations grow. The baryon density vanishes at $\mu_B=0$ by charge conjugation in the present prescription. At $\mu_B=300$ MeV it rises as the light-quark medium develops. These are representative cuts of the same homogeneous model used for the phase diagram. We check stationarity, the curvature with respect to the fields allowed to vary, and the flavor covariance before comparing pure-phase responses. At low temperature, failed entropy or covariance checks on individual branches leave gaps in the retained model states.

\subsection{Chiral transition temperatures in a magnetic field}
The lattice band comes from the continuum condensate results of Ref.~\cite{Bali:2011qj}. Figure~\ref{fig:thermal} shows how the condensate inflections and coexistence temperatures shift with the field. Each is normalized to the reference temperature of the same prescription at zero field. With the polynomial potential, the inflection temperature falls overall with increasing field for both interaction profiles, following the lattice trend of inverse magnetic catalysis. In the gap equations the field enters both the Landau degeneracy and the projected scalar vertex. For the Gaussian kernel the lowest-level vertex carries a factor $(1+b_f)^{-1}$ in Eq.~\eqref{eq:ritus}, which decreases with field. The resulting magnetic response allows the zero-temperature condensate to grow even as chiral restoration sets in at lower temperature.

\begin{widefigurehere}
\includegraphics[width=\textwidth]{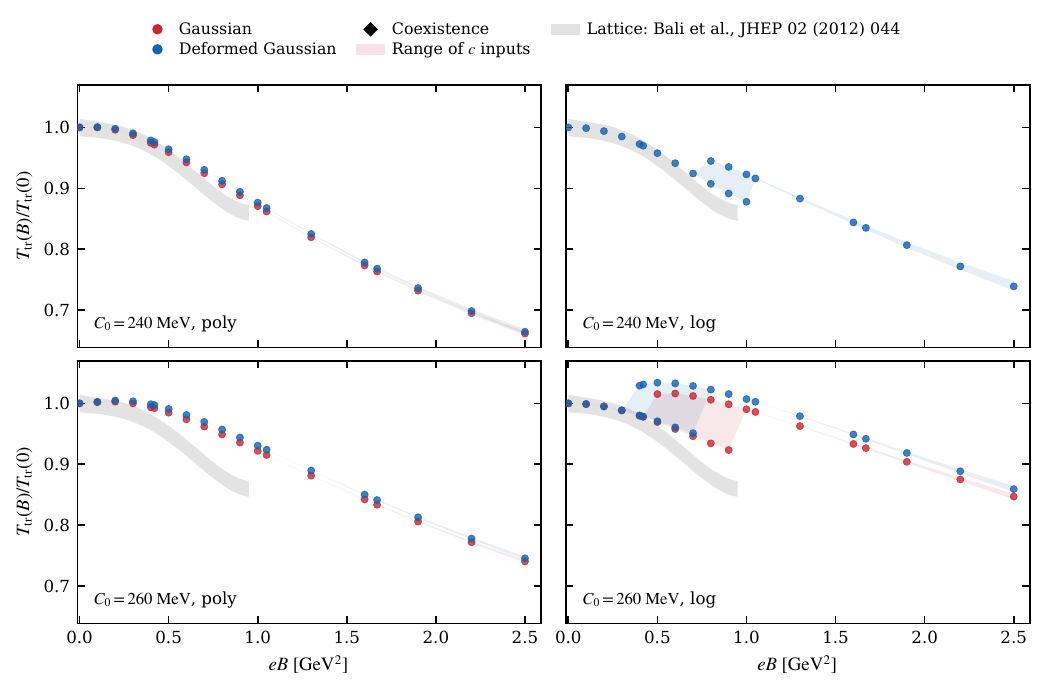}
\caption{Chiral transition temperatures relative to the zero-field scale. Circles mark condensate inflections and diamonds mark coexistence. Filled markers use the central value of $c$. Colored bands span the temperatures of the retained calibrations. The gray band gives the lattice interval.}\label{fig:thermal}
\end{widefigurehere}

Pagura et al.~\cite{Pagura:2016pwr} and G\'omez Dumm et al.~\cite{GomezDumm:2017iex} found a similar fall of the chiral restoration temperature in nonlocal NJL and PNJL models, respectively. With the logarithmic potential, some retained calibrations have two resolved inflections at intermediate fields. The lower inflection moves to lower temperature, and the upper one can exceed the zero-field reference. The fluctuations are evaluated on each thermal scale and in each pure phase at coexistence.

\FloatBarrier

\section{Topological response and scalar flavor mixing}\label{app:topology}
The axial Ward identity relates the topological susceptibility to the pseudoscalar flavor response in Eq.~\eqref{eq:ward}.
We use the continuum interpolation curves of Brandt et al.~\cite{Brandt:2024gso} within their published temperature interval.
The lattice thermal scale comes from the associated range of condensate inflection temperatures~\cite{Bali:2011qj,Bali:2012zg}.

\begin{widefigurehere}
\includegraphics[width=\textwidth]{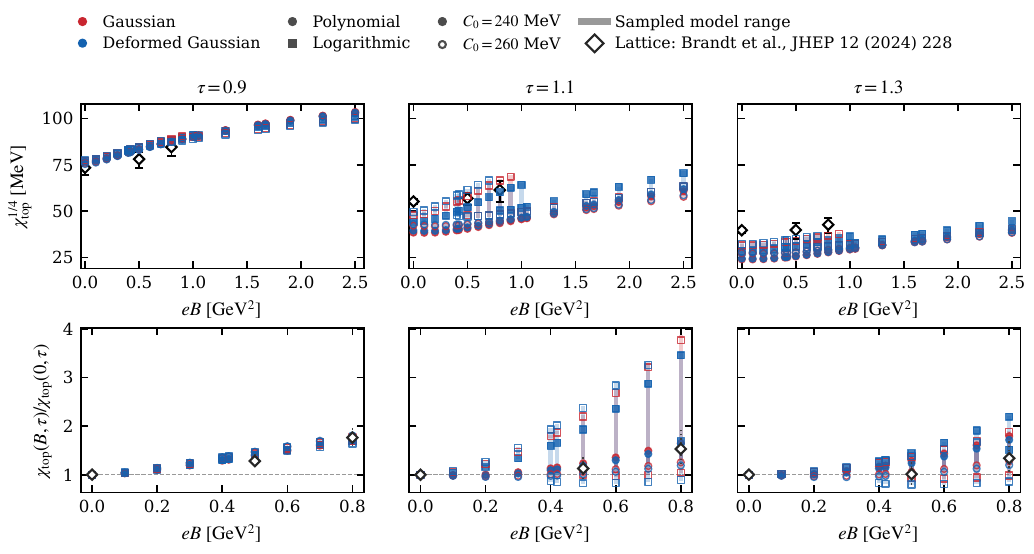}
\caption{Topological susceptibility at matched $\tau$ using field-dependent chiral scales. The upper row shows $\chi_{\rm top}^{1/4}$ and the lower row shows $\chi_{\rm top}(B,\tau)/\chi_{\rm top}(0,\tau)$. Colored segments span sampled model results. Lattice bars show interpolation uncertainties, and dotted segments show sensitivity to the chiral-scale bands.}\label{fig:topologyContext}
\end{widefigurehere}

In Fig.~\ref{fig:topologyContext}, the model follows the lattice trends below the transition. Above it, $\chi_{\rm top}^{1/4}$ depends more strongly on the Polyakov potential. We compare $\chi_{\rm top}$ with the normalized scalar difference $100m^2(\chi_\sigma-\chi_\delta)/f_K^4$ on the same equilibrium backgrounds at $\tau=1$ and $1.1$, using the normalization of Ref.~\cite{Ding:2026ewc}. In our two-flavor model the reference strange mass is $10m$, and $f_K=112.5$ MeV is the reference kaon decay constant. For some calibrations the topological susceptibility falls while the scalar difference rises. The two trends are especially clear for D260 with the logarithmic potential at $eB=2.51\,\mathrm{GeV}^2$. The Ward identity ties the topological signal to the pseudoscalar flavor response. The scalar difference can persist through the relaxation of the common color field. At coexistence we retain the responses of the individual phases.

Near $\tau=1$ the fourth root from the polynomial potential is close to the central continuum curve over the common fields at the central value of $c$. On the hot side it lies below the lattice curve. The fourth root compresses the temperature dependence, so similar values near the transition can accompany appreciable changes in $\chi_{\rm top}$ itself.

\section{Changes in the source vertices and the curvature}\label{app:endpoint-exchange}
Equation~\eqref{eq:geometrychange} uses each physical vertex and curvature on the same equilibrium state. We compare the two temperatures by varying the vertices while holding the curvature fixed. Write \(K_i=\widehat H_i^{-1}\) and \(V_j\) for the collection of scalar and density source pairs from \(\tau_0=1\) or \(\tau_1=1.1\). With \(L_{ij}=\ln[D(K_i,V_j)/S(K_i,V_j)]\), the average change due to the vertices with the curvature fixed at either temperature is
\begin{equation}
\Delta_V L=\tfrac12(L_{01}-L_{00}+L_{11}-L_{10}).
\end{equation}
The remainder is \(\Delta_H L=(L_{11}-L_{00})-\Delta_V L\). The separation applies to positive contractions in the chosen field coordinates. Changing from the color angle to the Polyakov loop can change the terms evaluated with vertices and curvature from different states because the Jacobian differs between the two temperatures.

\begin{widefigurehere}
\includegraphics[width=\textwidth]{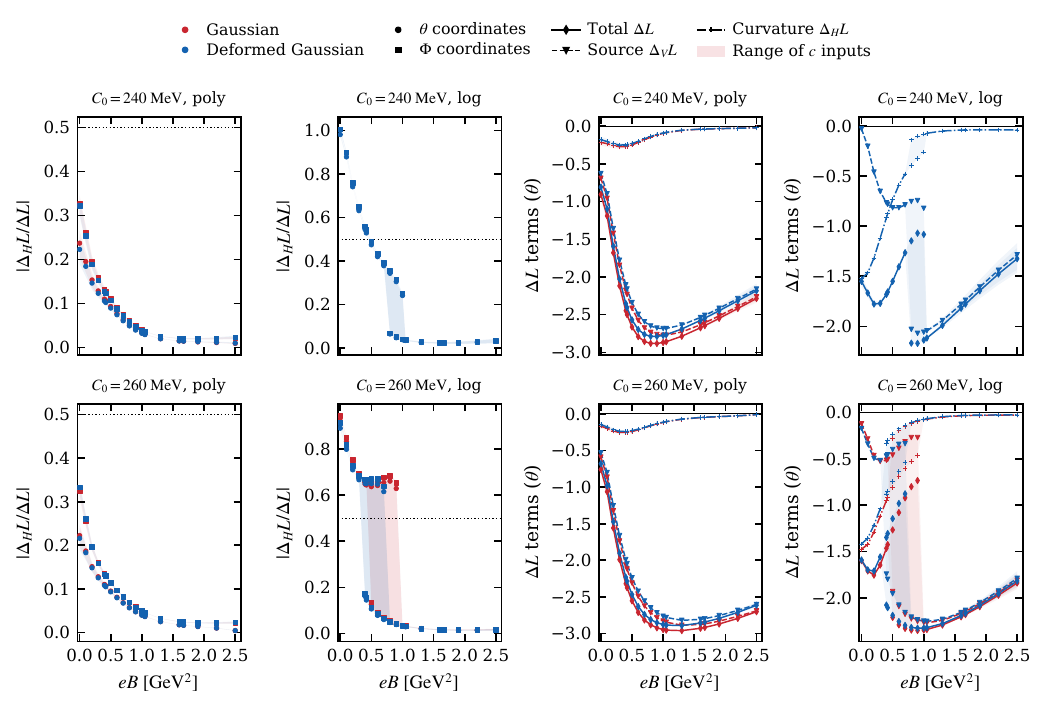}
\caption{Separate changes due to the source vertices and the curvature between $\tau=1$ and $1.1$. Left panels give the relative magnitude of the curvature term in two coordinates. Right panels give the signed changes in the angle coordinate. The plotted ranges cover the states included in the comparison. Left-panel values above unity indicate cancellation between the two terms.}\label{fig:off-path}
\end{widefigurehere}

Figure~\ref{fig:off-path} shows that at the sampled strong fields the source term outweighs the curvature term for either order of varying the vertices and curvature and for both choices of color coordinate. At weaker fields the balance can reverse. The separation of these contributions depends on the choice of coordinates.

At the largest field, \(eB=2.51\,\mathrm{GeV}^2\), the vertex change can be examined through the four combinations of temperatures \(T_i\) and backgrounds \(X_j\). For \(F_a(T,X)\) the response with \(K_a\) held fixed, the portion associated with background change is
\begin{equation}
\begin{split}
\Delta_XF=\frac14\sum_{a=0}^1\big[&
F_a(T_0,X_1)-F_a(T_0,X_0)\\
&+F_a(T_1,X_1)-F_a(T_1,X_0)\big].
\end{split}
\end{equation}
The rest of the change in the source vertices comes from their explicit temperature dependence. We evaluate the combinations of $T_i$ and $X_j$ without solving additional gap equations. The change in background increases the scalar contraction and decreases the mixed density contraction in both color coordinates. It accounts for most of the change in the log ratio. The magnitude in Eq.~\eqref{eq:strengthoverlap} uses the source vertices and curvature evaluated at the same equilibrium state.

\section{Unnormalized light-quark pressure derivatives}\label{app:abs-pressure}
\begin{figure*}[!tp]
\includegraphics[width=\textwidth]{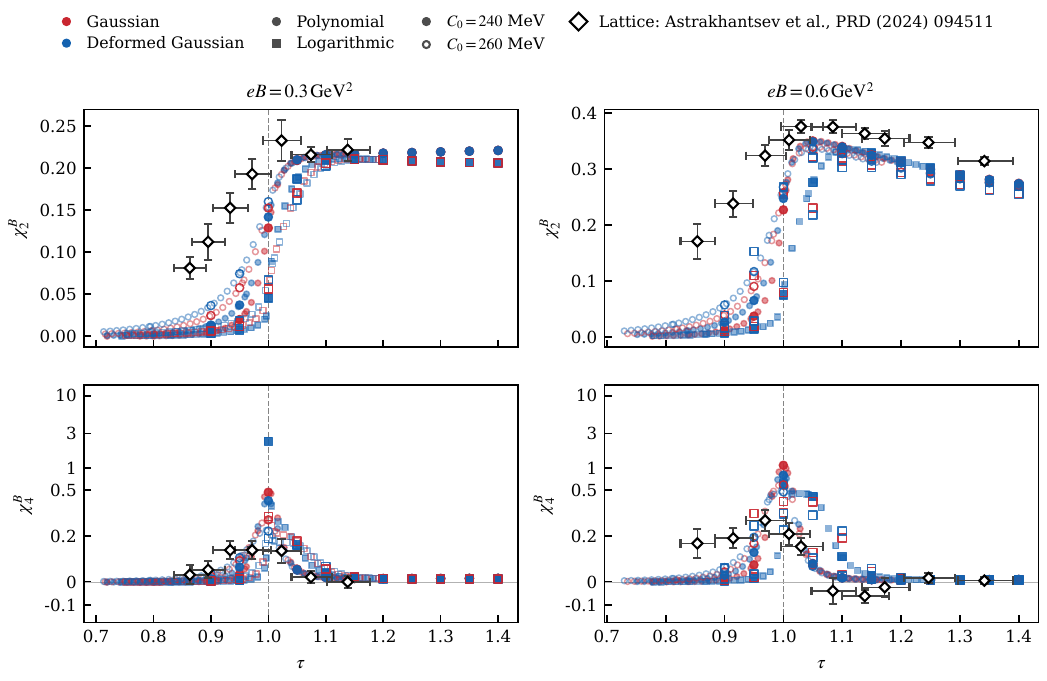}
\caption{Pressure derivatives for a common light-quark chemical potential before normalization. Lattice bars show the reported errors vertically and the chiral-scale range horizontally. Larger model markers denote direct solutions. Coexisting pure phases are shown separately. The quartic ordinate is linear near zero and logarithmic at larger magnitudes.}\label{fig:abs-press}
\end{figure*}

Figure~\ref{fig:abs-press} gives the numerator of Eq.~\eqref{eq:magneticratio}. The horizontal lattice ranges use the condensate band of Ref.~\cite{Bali:2011qj}, widened by \(3\) MeV in \(T_{\rm pc}\) to account for the separate scale uncertainty.

Above the transition at the larger common field, the model quartic response is positive. The lattice interval includes both signs as the condensate scale varies. In Fig.~\ref{fig:lattice-pressure}, pale diamonds at low temperatures mark central lattice values where the lower edge of the scale interval lies outside the zero-field tables. Each field's scale shift is shared across its lattice points. The denominator ranges propagate the marginal flavor errors.

The finite-field pressure data of Ref.~\cite{Astrakhantsev:2024mat} extend farther into the hot region at $eB=0.6\,\mathrm{GeV}^2$ than at $0.3\,\mathrm{GeV}^2$. At the larger field the comparison at $\tau=1.3$ uses the central scale. The normalized quadratic response remains above the central lattice estimates on the hot side.

The common model grid uses $\tau=0.90$ to $1.40$ in steps of $0.05$. Fields run from $0$ to $1.0\,\mathrm{GeV}^2$ in steps of $0.1$, then to $2.50\,\mathrm{GeV}^2$ in steps of $0.30$, with additional points at $0.42$, $1.05$, and $1.67\,\mathrm{GeV}^2$. The calculation in Appendix~\ref{app:endpoint-exchange} uses an additional point at $2.51\,\mathrm{GeV}^2$.

\bibliographystyle{apsrev4-2}
\linespread{0.96}
\bibliography{references}
\end{document}